\documentclass[11pt]{article}

\usepackage[a4paper,margin=25mm]{geometry}
\usepackage{graphicx}
\usepackage{bm}
\usepackage{amsmath,amssymb,amsthm}
\usepackage{mathrsfs}
\usepackage{bbm}
\usepackage{braket}
\usepackage[caption=false]{subfig}
\usepackage{authblk}
\usepackage{tikz}
\usepackage{hyperref}
\usepackage[normalem]{ulem}

\usepackage{aliascnt}
\usepackage{cleveref}
\theoremstyle{plain}
\newtheorem{thm}{Theorem}
\crefname{thm}{theorem}{theorems}
\Crefname{thm}{Theorem}{Theorems}

\newaliascnt{lem}{thm}
\newtheorem{lem}[lem]{Lemma}
\aliascntresetthe{lem}

\newaliascnt{cor}{thm}

\aliascntresetthe{cor}

\newaliascnt{prop}{thm}

\aliascntresetthe{prop}

\newaliascnt{conj}{thm}

\aliascntresetthe{conj}

\theoremstyle{definition}
\newaliascnt{ass}{thm}

\aliascntresetthe{ass}
\crefname{ass}{assumption}{assumptions}
\Crefname{ass}{Assumption}{Assumptions}

\newaliascnt{rem}{thm}

\aliascntresetthe{rem}

\newaliascnt{claim}{thm}

\aliascntresetthe{claim}

\newaliascnt{defn}{thm}

\aliascntresetthe{defn}

\newaliascnt{prob}{thm}

\aliascntresetthe{prob}

\newaliascnt{que}{thm}

\aliascntresetthe{que}

\newaliascnt{ex}{thm}

\aliascntresetthe{ex}

\title{Loading mesh-based geometry via signed distance functions for quantum engineering simulations}
\author[1]{Yuki Sato\thanks{Email: yuki-sato@mosk.tytlabs.co.jp}}
\author[1]{Hiroshi Yano}
\affil[1]{Toyota Central R\&D Labs., Inc.}
\date{}

\begin{document}
\maketitle

\begin{abstract}
Quantum algorithms for solving partial differential equations offer the potential to accelerate large-scale scientific and engineering simulations. 
However, their practical application requires efficient techniques for loading geometric information into quantum computers. 
In this work, we propose a framework for converting three-dimensional mesh-based geometries into block-encodings for quantum computation. 
The framework approximates a signed distance function using multivariate Chebyshev polynomials, constructs the corresponding diagonal operator as a matrix product operator (MPO), and converts it into a block-encoding through local unitary dilations. 
We establish a sufficient bound on the bond dimensions of an MPO that is independent of grid resolution for fixed polynomial degrees and patch decomposition of a computational domain. 
Furthermore, we formulate gauge optimization for an MPO as an equivalent semidefinite program, enabling global optimization of the subnormalization factor within the gauge family considered, with quantifiable optimality gaps.
Numerical experiments demonstrate accurate geometric representations with moderate bond dimensions, substantial reductions in subnormalization factors through gauge optimization, and improved geometric fidelity through multipatch approximation. 
Our framework provides an interface between conventional engineering geometry data and quantum algorithms for partial differential equations.
\end{abstract}

\section{Introduction}
Engineering simulations play an essential role in the design, development, and optimization of industrial products and systems. 
These simulations are often performed by solving partial differential equations (PDEs), which describe a broad range of physical phenomena, including heat transfer, fluid dynamics, and electromagnetics~\cite{renardy2004introduction}. 
The geometries of the systems being analyzed are typically provided as computer-aided design (CAD) models or surface meshes. 
Signed distance functions (SDFs) offer a convenient way to represent such geometries as spatially varying functions, with their zero level sets identifying geometric boundaries and their signs distinguishing interior and exterior regions. 
In industrial applications, it is often necessary to solve PDEs for extremely large and geometrically complex systems within practically acceptable computational times. 
Although large-scale simulations on modern supercomputers have advanced substantially~\cite{plimpton2019direct,zuo2019simulation}, the size and complexity of tractable systems remain limited.

A promising route to substantially reduce the computational costs of solving PDEs is the use of quantum computing. 
Quantum computing has attracted considerable attention as a new paradigm for faster computation than classical computing in many possible applications including a quantum PDE solver.
Quantum PDE solvers are mainly classified into three approaches depending on the type of PDE.
For steady-state problems, PDEs are discretized into a system of linear equations and are solved by using a quantum linear system algorithm (QLSA)~\cite{harrow2009quantum,childs2017quantum,cao2013quantum}.
For dynamic problems, PDEs are reduced to ordinary differential equations (ODEs) and can be solved by Hamiltonian simulation techniques or their variants ~\cite{jin2023quantum, jin2024quantum, gonzalez2023efficient, sato2024hamiltonian, brearley2024quantum, nakanishi2026hamiltonian}. 
By discretizing ODEs in the time direction, ODEs are also reduced to a system of linear equations with respect to history states that can be solved by QLSAs~\cite{berry2014high, berry2017quantum}.
For an eigenvalue problem of a PDE, spatial discretization of the PDE yields an eigenvalue problem of the discretized system that can be solved by using quantum phase estimation~\cite{childs2026quantum}.
In addition, their practical application requires quantum circuits that encode system-specific data, including spatially varying coefficients, material interfaces, and boundary information. 
Recent studies have increasingly focused on explicit constructions of quantum oracles and block-encodings for such data, highlighting the importance of accounting for data-encoding costs when assessing the end-to-end computational complexity of quantum PDE solvers.

Several recent studies have investigated explicit data-encoding techniques for quantum PDE solvers.
Quantum circuit constructions for spatially varying coefficient functions have been developed using diagonal operators and structured functional representations~\cite{sato2025quantum,guseynov2025gate,yano2026quantum}.
Recent developments include the encoding of geometric regions, boundary conditions, finite element mesh information, and heterogeneous material distributions~\cite{childs2026quantum,danz2026Implementation,alkadri2025Quantum,barthe2026How,jennings2025Simulating,jennings2026Physical}.
The importance of accounting for data-encoding costs has also been highlighted in end-to-end quantum resource and complexity analyses~\cite{childs2026quantum,jennings2025Simulating,jennings2026Physical}.
While these studies exploit specific representations of geometric and material information, geometric information in conventional engineering simulations is often provided in the form of CAD models or surface meshes.
Developing a systematic interface that converts such conventional geometry data into quantum circuits accessible to quantum PDE solvers is therefore an important step toward their practical application.

In this work, we propose a framework for loading conventional geometry data into quantum computers. 
Specifically, we transform a geometry given by a triangle mesh into a diagonal operator whose entries encode a signed distance function (SDF).
By combining multivariate Chebyshev approximation with MPO representations of coordinate operators, we construct the SDF operator without explicitly evaluating the SDF at every computational grid point. 
We establish a sufficient upper bound on the bond dimensions that is independent of grid resolution for fixed polynomial degrees and patch decomposition of the computational domain. 
To convert the resulting MPO into an efficient block-encoding, we formulate gauge optimization as an equivalent semidefinite program and develop a matrix-free solver that enables the assessment of global optimality within the gauge family considered. 
Through numerical experiments on representative and complex geometries, we investigate the geometric accuracy, bond dimensions, and block-encoding subnormalization factors. 
These results establish a systematic interface between conventional geometry representations in computer-aided engineering (CAE) and quantum PDE solvers.

The remainder of this paper is organized as follows.
Section~\ref{sec:method} presents the proposed framework for embedding input geometries into block-encoded operators, including the Chebyshev approximation of signed distance functions, their MPO representations, low-rank approximation of polynomial coefficients, theoretical analysis of bond dimensions of an MPO, and block-encoding construction with gauge optimization.
Section~\ref{sec:results} provides numerical results for representative three-dimensional geometries where we evaluate approximation accuracy, required bond dimensions, and block-encoding subnormalization factors.
We further provide an example of embedding a more complex geometry to demonstrate the practicality of our framework.
Finally, we conclude this study, summarizing the findings and discussing directions for future work in Section~\ref{sec:conclusion}.

\section{Method} \label{sec:method}

\subsection{Overview}
We consider a three-dimensional computational domain defined as
\begin{equation}
    B := [a_1, b_1] \times [a_2, b_2] \times [a_3, b_3],
\end{equation}
on which a PDE with spatially varying coefficients is supposed to be defined.
For example, the Poisson equation with spatially varying coefficients is given as follows.
\begin{align}
    -\nabla \cdot \left( c(\mathbf{x}) \nabla u(\mathbf{x}) \right) = f(\mathbf{x}) \quad \text{in} ~ B,
\end{align}
where $\mathbf{x} \in B$ is the spatial coordinate, $u(\mathbf{x})$ is the unknown scalar field, $c(\mathbf{x})$ is a spatially varying diffusion coefficient, and $f(\mathbf{x})$ is a given source term.
To solve a PDE on a quantum computer, we first need to discretize the computational domain.
Here, we use $n_1$, $n_2$, and $n_3$ qubits for the $x$, $y$, and $z$ directions, respectively, with $n:=n_1+n_2+n_3$, corresponding to a uniform grid of size $2^{n_1} \times 2^{n_2} \times 2^{n_3}$. 
We then need to encode the coefficient $c(\mathbf{x})$ evaluated at the grid points into a quantum operator.

In the present study, we focus on problems in which PDE coefficients depend on whether a grid point lies inside or outside a geometry of interest.
Specifically, we consider a computational domain containing geometric structures or material regions, where $c(\mathbf{x})$ represents a material-dependent coefficient.
To represent such geometric information, we employ the signed distance function (SDF), which is widely used to describe geometric shapes and boundaries~\cite{osher2004level, gibou2018review}.
By applying a step function to the SDF, piecewise-constant coefficients $c(\mathbf{x})$ can be readily constructed according to whether each grid point lies inside or outside the geometry.
Thus, we construct a diagonal geometry-dependent operator whose diagonal entries are given by the SDF values evaluated at the grid points.
To implement such an operator on a quantum computer, we employ block-encoding~\cite{gilyen2019quantum}, a technique that embeds a generally non-unitary operator into a subblock of a larger unitary operator.

\begin{figure}[t]
    \centering
    \includegraphics[width=\textwidth]{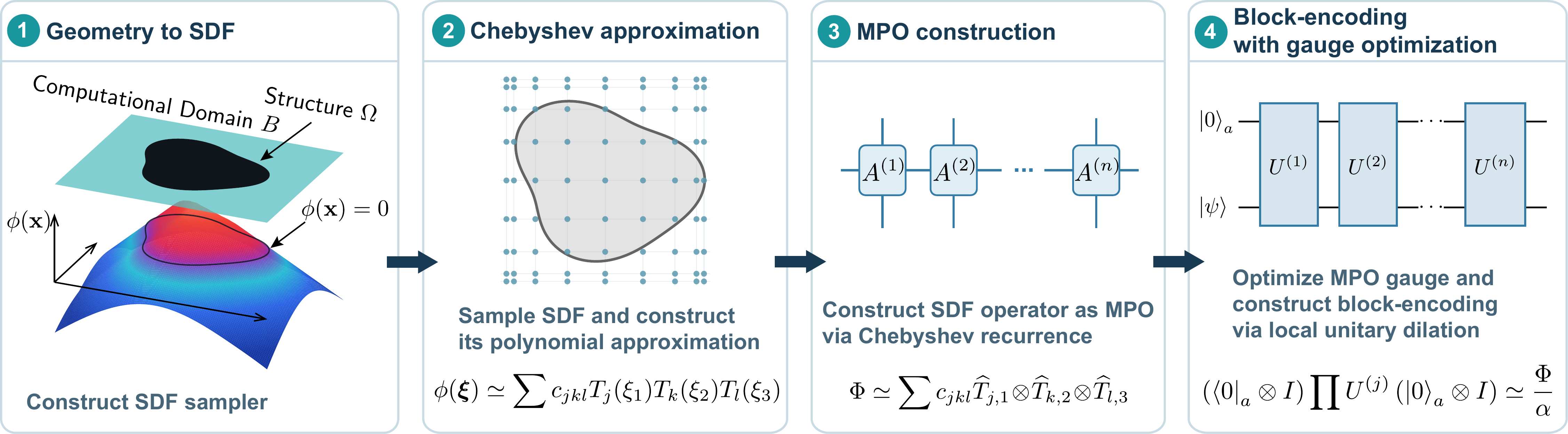}
    \caption{Schematic overview of the proposed framework for embedding geometric information into quantum computation.
    (1) A geometry $\Omega$ represented by a triangle mesh is converted into a signed distance function (SDF), $\phi(x)$.
    (2) The SDF is sampled at Chebyshev-Lobatto nodes to construct a multivariate Chebyshev polynomial approximation, avoiding direct evaluation of the SDF at every grid point.
    (3) An MPO approximation of the corresponding diagonal SDF operator $\Phi$ is constructed using Chebyshev recurrence relations applied to coordinate operators.
    (4) The MPO gauge is optimized to reduce the block-encoding subnormalization factor $\alpha$, and the resulting MPO is converted into a block-encoding through local unitary dilations.
    The two-dimensional geometry is shown for illustration, whereas the proposed framework is developed for three-dimensional geometries.}
    \label{fig:framework}
\end{figure}

Figure~\ref{fig:framework} provides a schematic overview of the proposed framework, which converts geometric information into a block-encoded SDF operator.
The procedure consists of the following steps:
\begin{enumerate}
    \item Generate an SDF, $\phi(x)$, from a triangle mesh representing a geometry $\Omega$ (Section~\ref{sec:sdf}).
    \item Sample SDF at Chebyshev-Lobatto nodes and determine coefficients of a multivariate Chebyshev polynomial approximation of the SDF. This avoids direct evaluation of the SDF at every grid point (Section~\ref{sec:sdf_approx}).
    \item Construct an MPO approximation of the diagonal SDF operator $\Phi$ whose diagonal entries correspond to SDF values at grid points. The MPO is constructed using Chebyshev recurrence relations applied to coordinate operators, avoiding construction of any full matrices (Section~\ref{sec:MPO}).
    \item Optimize the MPO gauge to reduce the subnormalization factor $\alpha$ for block-encoding and convert the resulting MPO into a block-encoding through local unitary dilations (Sections~\ref{sec:BE_mpo} and \ref{sec:gauge_optimization}).
\end{enumerate}
The following subsections describe these steps in detail.

\subsection{Signed distance function from a triangle mesh} \label{sec:sdf}
Consider a surface mesh consisting of triangles.
We assume that the mesh represents a closed surface $\partial\Omega$, where $\Omega\subset B$ denotes the interior region. For an arbitrary point $\mathbf{x}=( x_1, x_2, x_3 )\in B$, the Euclidean distance to the boundary is defined as
\begin{equation}
    d(\mathbf{x},\partial\Omega)
    :=
    \inf_{\mathbf{y}\in\partial\Omega}
    \|\mathbf{x}-\mathbf{y}\|_2.
    \label{eq:unsigned-distance}
\end{equation}
We also define the signed distance function by
\begin{equation}
    \phi(\mathbf{x})
    :=
    \begin{cases}
        d(\mathbf{x},\partial\Omega), & \mathbf{x}\in\Omega,\\
        -d(\mathbf{x},\partial\Omega), & \mathbf{x}\notin\Omega,
    \end{cases}
    \label{eq:sdf-definition}
\end{equation}
where
\begin{equation}
    \partial\Omega := \{\mathbf{x}\in B\mid\phi(\mathbf{x})=0\}.
\end{equation}
Thus, the interior and exterior regions are characterized by the sign of the function $\phi(\mathbf{x})$.
To evaluate the SDF value, the unsigned distance is first evaluated by searching for the nearest triangle or nearest point on the surface. Then, the SDF can be represented as
\begin{equation}
    \phi(\mathbf{x})=
    \left(2\mathbbm{1}_\Omega(\mathbf{x})-1\right)
    d(\mathbf{x},\partial\Omega),
    \label{eq:sdf-indicator-form}
\end{equation}
where $\mathbbm{1}_\Omega(\mathbf{x})$ is the indicator function defined as
\begin{equation}
    \mathbbm{1}_\Omega(\mathbf{x})
    :=
    \begin{cases}
        1, & \mathbf{x}\in\Omega,\\
        0, & \mathbf{x}\notin\Omega.
    \end{cases}
\end{equation}
The indicator function can be implemented, for example, by an odd--even ray-casting test, which determines whether a point lies inside or outside a closed surface based on the parity of the number of ray--surface intersections~\cite{ogayar2005point}.
Given the surface mesh, the SDF can thus be evaluated at arbitrary query points without explicitly constructing its values over the entire computational grid.

\subsection{Polynomial approximation of signed distance function} \label{sec:sdf_approx}

Direct evaluation of the SDF at every point of the computational grid requires an exponentially large number of function evaluations in the number of qubits. 
To avoid this, we construct a multivariate Chebyshev polynomial approximation of the SDF using its values sampled at Chebyshev–Lobatto nodes.
To improve the approximation of geometrically complex structures, we also allow the computational domain to be partitioned into multiple subdomains.

Let $B^{(p)}$ denote the domain defined as
\begin{equation}
    B^{(p)} := [a_1^{(p)}, b_1^{(p)}] \times [a_2^{(p)}, b_2^{(p)}] \times [a_3^{(p)}, b_3^{(p)}],
\end{equation}
where $a_\mu \leq a_\mu^{(p)}, b_\mu^{(p)} \leq b_\mu$.
Here, $B^{(p)}$ is either $B$ itself or a subdomain (patch) satisfying $\bigcup_p B^{(p)} = B$ and $B^{(p)} \cap B^{(p')} = \emptyset$ for $p \neq p'$. 
For $x_\mu\in[a_\mu^{(p)}, b_\mu^{(p)}]$, we introduce the normalized coordinate, as follows.
\begin{align}
    \xi_\mu^{(p)}(x_\mu) : =\frac{2 x_\mu - (a_\mu^{(p)} + b_\mu^{(p)})}{b_\mu^{(p)} - a_\mu^{(p)}} \in [-1,1].
\end{align}
Using this coordinate, we approximate the SDF on $B^{(p)}$ as
\begin{equation}
    \tilde\phi^{(p)}(x_1,x_2,x_3)
    :=
    \sum_{j=0}^{d_1^{(p)}}
    \sum_{k=0}^{d_2^{(p)}}
    \sum_{l=0}^{d_3^{(p)}}
    c_{jkl}^{(p)}
    T_j(\xi_1^{(p)}(x_1))
    T_k(\xi_2^{(p)}(x_2))
    T_l(\xi_3^{(p)}(x_3)),
    \label{eq:cheb-3d}
\end{equation}
where $d_1^{(p)}$, $d_2^{(p)}$, and $d_3^{(p)}$ denote the polynomial degrees for each subdomain, and $T_d(\xi)$ is the degree-$d$ Chebyshev polynomial of the first kind defined by
\begin{equation}
    T_d(\xi) := \cos(d\arccos\xi),
    \label{eq:cheb-definition}
\end{equation}
and $c_{jkl}^{(p)}$ is the coefficients.
To obtain the coefficients $c_{jkl}^{(p)}$, we first consider a Chebyshev polynomial approximation of a univariate function $\theta(x)$ by the form $\theta(x) \approx \sum_j^d c_j T_j (\xi(x))$.
Let $\eta_j$ denote the degree-$d$ Chebyshev--Lobatto nodes and $x_\mu (\eta_j)$ denote the coordinate corresponding to the node $\eta_j$ defined as
\begin{align}
    \eta_j &:= \cos\left(\frac{\pi j}{d}\right),
    \qquad j=0,1,\ldots,d,
    \label{eq:lobatto-node} \\
    x_\mu (\eta_j) &:= \frac{b_\mu^{(p)} - a_\mu^{(p)}}{2} \eta_j + \frac{a_\mu^{(p)} + b_\mu^{(p)}}{2}.
\end{align}
With $\theta_j = \theta(x_\mu(\eta_j))$, we calculate
\begin{equation}
    c_j'
    :=
    \frac{1}{d}
    \left[
    \theta_0+(-1)^j \theta_d + 2 \sum_{j'=1}^{d-1} \theta_{j'} \cos\left(\frac{\pi jj'}{d}\right)
    \right],
    \qquad j=0,1,\ldots,d,
    \label{eq:dct1}
\end{equation}
and then obtain the coefficient as
\begin{equation}
    c_j=
    \begin{cases}
        \frac{1}{2} c_j', & j=0\ \mathrm{or}\ j=d,\\
        c_j', & 1\le j\le d-1.
    \end{cases}
    \label{eq:dct1-endpoint}
\end{equation}
This is equivalent to a type-I discrete cosine transform (DCT-I). 
For the SDF, which is a three-variable function, the coefficients $c_{jkl}^{(p)}$ are obtained by successively applying the one-dimensional DCT-I-type transform along each coordinate axis, using the function values sampled on a tensor-product Chebyshev--Lobatto grid with $d_\mu^{(p)}+1$ nodes along each coordinate direction $\mu\in\{1,2,3\}$.

\subsection{Matrix product operator of signed distance operator}
\label{sec:MPO}

In this study, we introduce an SDF operator, which is diagonal in the computational basis, with diagonal entries equal to the SDF value evaluated at the corresponding grid points of the computational domain. 
To construct the SDF operator, we first define coordinate operators on the computational domain.

For the $x_\mu$ direction, let the computational basis of the $n_\mu$ qubits be denoted by
\begin{equation}
    \ket{m_\mu} := \ket{m_{\mu, 1} m_{\mu, 2} \cdots m_{\mu, n_\mu}},
    \qquad m_{\mu, j} \in \{0,1\},
\end{equation}
where $m_\mu = \sum_{j=1}^{n_\mu}2^{n_\mu-j} m_{\mu, j}$.
We associate each computational basis state with a grid point. 
That is, the coordinate of the $m_\mu$-th grid point along with the $x_\mu$-axis is given as
\begin{equation}
    x_{\mu, m_\mu}
    = a_\mu+(b_\mu-a_\mu)\frac{m_\mu}{2^{n_\mu}-1}.
    \label{eq:uniform-grid}
\end{equation}
The corresponding position operator is defined as
\begin{equation}
    X_\mu
    :=\sum_{m_\mu = 0}^{2^{n_\mu} - 1}
    x_{\mu, m_\mu}
    \ket{m_\mu} \! \bra{m_\mu}.
    \label{eq:position-operator-1d}
\end{equation}
For a subdomain $B^{(p)}$, we introduce the normalized position operator defined as
\begin{equation}
    \Xi_\mu^{(p)}
    :=\frac{2 X_\mu - (a_\mu^{(p)} + b_\mu^{(p)}) I_{2^n_\mu}}{b_\mu^{(p)} - a_\mu^{(p)}},
    \label{eq:normalized-position-operators}
\end{equation}
where $I_{2^{n_\mu}}$ is the $2^{n_\mu}\times2^{n_\mu}$ identity.
To restrict the polynomial approximation to the subdomain, we also introduce a projector $\Pi_\mu^{(p)}$ onto the computational basis states corresponding to grid points in $[a_\mu^{(p)}, b_\mu^{(p)}]$.
The exact diagonal SDF operator $\Phi$ is then approximated by a diagonal operator $\tilde{\Phi}$ as
\begin{align}
    \Phi
    &=\sum_{m_1, m_2, m_3}
    \phi(x_{1, m_1},x_{2, m_2}, x_{3, m_3})
    \ket{m_1} \! \ket{m_2} \! \ket{m_3} \! \bra{m_1} \! \bra{m_2} \! \bra{m_3} \nonumber\\
    &\approx
    \sum_p
    \sum_{j=0}^{d_1^{(p)}}
    \sum_{k=0}^{d_2^{(p)}}
    \sum_{l=0}^{d_3^{(p)}}
    c_{jkl}^{(p)}
    \left( T_j(\Xi_1^{(p)}) \otimes
    T_k(\Xi_2^{(p)}) \otimes
    T_l(\Xi_3^{(p)}) \right) \left( \Pi_1^{(p)} \otimes \Pi_2^{(p)} \otimes \Pi_3^{(p)} \right) \nonumber \\
    &=:\tilde\Phi.
    \label{eq:diagonal-mpo}
\end{align}
Since the size of the SDF operator is exponentially large, explicitly constructing it on a classical computer would be intractable for large grids. 

Instead, we exploit the polynomial structure of Eq.~\eqref{eq:diagonal-mpo} to directly construct its MPO representation without forming the full matrix. 
Before describing this construction, we briefly introduce the MPO representation.
A general $2^n\times2^n$ matrix can be expressed in the form of MPO, as follows.
\begin{equation}
    \sum_{s,t\in\{0,1\}^{n}}
    \left(
    \sum_{\gamma_1,\ldots,\gamma_{n-1}}
    A^{(1)}_{1,\gamma_1,s_1,t_1}
    A^{(2)}_{\gamma_1,\gamma_2,s_2,t_2}
    \cdots
    A^{(n)}_{\gamma_{n-1},1,s_n,t_n}
    \right)
    \ket{s}\!\bra{t},
    \label{eq:mpo-definition}
\end{equation}
where
\begin{equation}
    A^{(k)}\in\mathbb{C}^{\chi_{k-1}\times\chi_k\times2\times2},
    \qquad \chi_0=\chi_n=1,
    \label{eq:A_k}
\end{equation}
and $\chi_k$ denotes the bond dimension.
MPOs are often expressed by graphical representation, as follows.

\begin{center}
\begin{tikzpicture}[
    tensor/.style={
        draw,
        circle,
        minimum size=10mm
    }
]

\node[tensor] (A1) at (0,0) {$A^{(1)}$};
\node[tensor] (A2) at (2,0) {$A^{(2)}$};
\node         (dots) at (4,0) {$\cdots$};
\node[tensor] (An) at (6,0) {$A^{(n)}$};

\draw (A1.east) -- node[above] {$\gamma_1$} (A2.west);
\draw (A2.east) -- node[above] {$\gamma_2$} ++(0.6,0);
\draw (An.west) -- node[above, pos=0.7] {$\gamma_{n-1}$} ++(-0.6,0);

\draw (A1.north) -- node[right] {$t_1$} ++(0,0.8);
\draw (A2.north) -- node[right] {$t_2$} ++(0,0.8);
\draw (An.north) -- node[right] {$t_n$} ++(0,0.8);
\draw (A1.south) -- node[right] {$s_1$} ++(0,-0.8);
\draw (A2.south) -- node[right] {$s_2$} ++(0,-0.8);
\draw (An.south) -- node[right] {$s_n$} ++(0,-0.8);

\end{tikzpicture}
\end{center}
where each node represents a local tensor and each edge the physical or bond index.

For the uniform grid considered here, the position operator $\Xi_\mu^{(p)}$ can be represented exactly as an MPO with bond dimension two. 
To construct this representation, we define
\begin{equation}
    w_k^{(p)}
    := \frac{2(b_\mu-a_\mu)}{b_\mu^{(p)}-a_\mu^{(p)}}
    \frac{2^{n_\mu-k}}{2^{n_\mu}-1}.
\end{equation}
Then, one explicit construction of the MPO is given by the following local matrix-valued tensors:
\begin{align}
    A^{(1)}
    &=
    \begin{pmatrix}
        \xi_\mu^{(p)} (a_\mu) I + w_1^{(p)} \ket{1} \! \bra{1} & I
    \end{pmatrix}, \\
    A^{(k)}
    &=
    \begin{pmatrix}
        I & 0 \\
        w_k^{(p)} \ket{1} \! \bra{1} & I
    \end{pmatrix},
    \qquad 2\le k\le n_\mu-1, \\
    A^{(n_\mu)}
    &=
    \begin{pmatrix}
    I \\
    w_{n_\mu}^{(p)} \ket{1} \! \bra{1}
    \end{pmatrix},
\end{align}
where $I$ is the $2 \times 2$ identity matrix. 
Since $\Xi_1^{(p)}$, $\Xi_2^{(p)}$, and $\Xi_3^{(p)}$ are diagonal, the Chebyshev recurrence can be applied to perform the polynomial transformation of the normalized position operator.

However, the normalized position operator $\Xi_\mu^{(p)}$ may have eigenvalues outside $[-1,1]$ because the normalization is defined with respect to the subdomain $B^{(p)}$ rather than the entire computational domain $B$. 
Since Chebyshev polynomials grow exponentially with their degree outside this interval, directly applying the standard recurrence may lead to numerical instability.
To avoid this issue, we introduce a projector into the Chebyshev recurrence, restricting the polynomial transformation to the grid points within the corresponding subdomain. 
Specifically, we define
\begin{equation}
    \widehat{T}_{\mu, 0}^{(p)} = \Pi_\mu^{(p)},\qquad
    \widehat{T}_{\mu, 1}^{(p)} = \Xi_\mu^{(p)} \Pi_\mu^{(p)}, \qquad
    \widehat{T}_{\mu, d+1}^{(p)} = 2 \Xi_\mu^{(p)} \Pi_\mu^{(p)} \widehat{T}_{\mu, d}^{(p)} - \widehat{T}_{\mu, d-1}^{(p)}.
    \label{eq:operator-cheb-x}
\end{equation}
Since $\Xi_\mu^{(p)}$ and $\Pi_\mu^{(p)}$ commute, this recurrence yields $\widehat{T}_{\mu, d}^{(p)} = T_d(\Xi_\mu^{(p)}) \Pi_\mu^{(p)}$.
That is, we can directly use this recurrence to obtain the MPO representations of the operator $T_d (\Xi_\mu^{(p)}) \Pi_\mu^{(p)}$. 
The approximate SDF operator is then represented as
\begin{equation}
    \tilde\Phi
    =
    \sum_p 
    \sum_{j=0}^{d_1^{(p)}}
    \sum_{k=0}^{d_2^{(p)}}
    \sum_{l=0}^{d_3^{(p)}}
    c_{jkl}^{(p)}
    \widehat{T}_{1, j}^{(p)} \otimes
    \widehat{T}_{2, k}^{(p)} \otimes
    \widehat{T}_{3, l}^{(p)} .
    \label{eq:mpo-cheb-sdf}
\end{equation}

Chebyshev polynomial expansions combined with MPO representations have previously been employed for spectral analysis of quantum many-body Hamiltonians~\cite{yang2020probing}. 
Here, we apply such a polynomial-based MPO construction to the diagonal coordinate operators to represent the signed distance function of an input geometry.
In the numerical implementation, compression of MPO based on the singular value decomposition is applied after computing every sum and product of MPOs to prevent extreme growth of the bond dimensions.

\subsubsection{Low-rank approximation of coefficient tensor}
\label{sec:coefficient-lowrank}

While Eq.~\eqref{eq:mpo-cheb-sdf} can be used to construct the MPO representation of the SDF operator, it includes $(d_1^{(p)} + 1)(d_2^{(p)} + 1) (d_3^{(p)} + 1)$ terms, each of which requires addition and compression for MPO.
To reduce this computational cost for assembling MPO, we can employ low-rank approximation of the coefficient tensor $c_{jkl}^{(p)}$. 
Specifically, we apply the truncated higher-order singular value decomposition (HOSVD)~\cite{de2000best, de2000multilinear} which gives a Tucker representation, as follows.
\begin{equation}
    c_{jkl}^{(p)} \approx
    \sum_{a=1}^{r_1^{(p)}} 
    \sum_{b=1}^{r_2^{(p)}} 
    \sum_{c=1}^{r_3^{(p)}}
    \rho_{abc}^{(p)} u^{(p)}_{1, ja} u^{(p)}_{2, kb} u^{(p)}_{3, lc},
    \label{eq:coefficient-tucker}
\end{equation}
where $\rho_{abc}^{(p)}$ is a component of a core tensor, $u^{(p)}_{1, ja}$,  $u^{(p)}_{2, kb}$ and $u^{(p)}_{3, lc}$ are components of singular vectors, respectively, and $r_1^{(p)}$, $r_2^{(p)}$, and $r_3^{(p)}$ are tensor ranks satisfying $1 \leq r_\mu^{(p)} \leq d_\mu^{(p)}+1$ for every $\mu$.
Let the univariate polynomials be defined as
\begin{equation}
    F_{1,a}^{(p)}(\xi_1) = \sum_{j=0}^{d_1^{(p)}} u_{1, ja}^{(p)} T_j(\xi_1), \quad
    F_{2, b}^{(p)}(\xi_2) = \sum_{k=0}^{d_2^{(p)}} u_{2, kb}^{(p)} T_k(\xi_2),\quad
    F_{3, c}^{(p)}(\xi_3) = \sum_{l=0}^{d_3^{(p)}} u_{3, lc}^{(p)} T_l(\xi_3).
    \label{eq:separated-polynomials}
\end{equation}
Then, the low-rank approximation of the coefficient tensor yields
\begin{equation}
    \tilde{\Phi}
    \approx
    \sum_p
    \sum_{a=1}^{r_1^{(p)}} 
    \sum_{b=1}^{r_2^{(p)}} 
    \sum_{c=1}^{r_3^{(p)}}
    \rho_{abc}^{(p)}
    \left( F_{1, a}^{(p)}(\Xi_1^{(p)}) \otimes
    F_{2, b}^{(p)}(\Xi_2^{(p)}) \otimes
    F_{3, c}^{(p)}(\Xi_3^{(p)}) \right) \left( \Pi_1^{(p)} \otimes \Pi_2^{(p)} \otimes \Pi_3^{(p)} \right).
    \label{eq:mpo-approx-sdf}
\end{equation}

The original representation contains $(d_1^{(p)} + 1)(d_2^{(p)} + 1)(d_3^{(p)} + 1)$ terms, whereas the low-rank approximation contains at most $r_1^{(p)} r_2^{(p)} r_3^{(p)}$ terms. 
This reduces the number of applications of addition and subsequent compressions when $r_1^{(p)} r_2^{(p)} r_3^{(p)} \ll (d_1^{(p)} + 1) (d_2^{(p)} + 1) (d_3^{(p)} + 1)$.

\subsubsection{Upper bound of required bond dimensions}
We derive a sufficient upper bound on the bond dimensions of an MPO for the exact construction of the finite Chebyshev expansion in Eq.~\eqref{eq:mpo-cheb-sdf}.
Importantly, the bound applies not only to the final MPO but also to all intermediate operators generated by the Chebyshev recurrence in Eq.~\eqref{eq:operator-cheb-x} and the subsequent MPO assembly.
The same bound also applies to the construction in Eq.~\eqref{eq:mpo-approx-sdf}, where the low-rank approximation is applied to the coefficient tensor.
\begin{thm}[Sufficient bond dimension for exact MPO construction]
    \label{thm:exact_mpo_bond}
    Consider the finite Chebyshev expansion in Eq.~\eqref{eq:mpo-cheb-sdf} on $P$ rectangular patches.
    Let $d_\mu^{(p)}\geq 0$ denote the maximum Chebyshev degree in direction $\mu\in\{1,2,3\}$ on patch $p$, and let $q_\mu^{(p)}:=d_\mu^{(p)}+1$.
    For each patch, introduce
    \begin{align}
        R_1^{(p)}
        &:=q_1^{(p)}+2, \label{eq:R1} \\
        R_2^{(p)}
        &:=q_2^{(p)}
        \min\{q_1^{(p)},q_3^{(p)}\}
        +2\min\{q_1^{(p)},
        q_2^{(p)}q_3^{(p)}\}, \label{eq:R2} \\
        R_3^{(p)}
        &:=q_3^{(p)}
        +2\min\{q_1^{(p)}q_2^{(p)},
        q_3^{(p)}\}. \label{eq:R3}
    \end{align}
    Then a sufficient maximum bond dimension for exactly representing the operator in Eq.~\eqref{eq:mpo-cheb-sdf} as an MPO is
    \begin{equation}
        D_{\mathrm{suff}}
        :=
        \max\left\{
        \sum_{p=1}^{P}R_1^{(p)},
        \sum_{p=1}^{P}R_2^{(p)},
        \sum_{p=1}^{P}R_3^{(p)}
        \right\}. \label{eq:exact_mpo_bond_bound}
    \end{equation}
    That is, if MPO compression retains all nonzero singular values up to a bond dimension $D\geq D_{\mathrm{suff}}$, the Chebyshev recurrence in Eq.~\eqref{eq:operator-cheb-x}, followed by sequential MPO addition and compression, constructs Eq.~\eqref{eq:mpo-cheb-sdf} exactly.
    The same conclusion holds for the construction in Eq.~\eqref{eq:mpo-approx-sdf}, provided that the coefficients and polynomial factors obtained from the Tucker decomposition are treated exactly.
    
    In particular, if all patches use the same degree
    $d_1^{(p)}=d_2^{(p)}=d_3^{(p)}=d$, the general bound simplifies to
    \begin{equation}
        D_{\mathrm{suff}} = P(d+1)(d+3).
        \label{eq:exact_mpo_bond_isotropic}
    \end{equation}
\end{thm}
The sufficient bound on the bond dimensions $D_{\mathrm{suff}}$ depends on the Chebyshev degrees and the patch decomposition, but not on the number of grid points.
This is consistent with the established low-rank representability of polynomial functions under binary tensorization~\cite{khoromskij2011Odlog,oseledets2011TensorTrain}.
We emphasize that the theorem guarantees exact construction of the specified finite polynomial, rather than exact representation of the original SDF.
Furthermore, the guarantee assumes rank-only compression without discarding nonzero singular values.
The SVD-based truncation tolerance used in our numerical implementation may introduce additional approximation errors by discarding nonzero singular values, even when the maximum allowed bond dimension satisfies $D \geq D_\mathrm{suff}$.
A detailed proof for Theorem~\ref{thm:exact_mpo_bond} is given in Appendix~\ref{app:exact_mpo_bond}.

\subsection{Block-encoding of MPO} \label{sec:BE_mpo}
A block-encoding is a technique to embed a general matrix $A$ into a subblock of a unitary matrix $U$.
The matrix $U$ is called an $(\alpha,a)$ block-encoding of $A$ if it satisfies 
\begin{equation}
    A = \alpha
    \left(\bra{0}^{\otimes a}\otimes I\right)
    U
    \left(\ket{0}^{\otimes a}\otimes I\right)
    ,
    \label{eq:block-encoding-definition}
\end{equation}
where $\alpha$ is the subnormalization factor, and $a$ is the number of ancilla qubits.
We construct a block-encoding of $\tilde\Phi$ using the local dilation approach proposed by Ref.~\cite{nibbi2024block}, which we briefly describe here.
Each local tensor of an MPO, $A^{(k)}$, is viewed as a linear map from $\mathbb{C}^{\chi_{k-1}}\otimes\mathbb{C}^{2}$ to $\mathbb{C}^{\chi_k}\otimes\mathbb{C}^{2}$, which is described by a matrix $M$ whose elements correspond to
\begin{equation}
    M_{2\gamma_k + s, 2\gamma_{k-1} + t}^{(k)}
    = A^{(k)}_{\gamma_{k-1},\gamma_k,s,t}.
    \label{eq:local-map-components}
\end{equation}
For implementation convenience, each bond dimension is padded with zeros to powers of two. 
Let $\chi:=2^{\lceil \log_2 \max(\chi_{k-1},\chi_k) \rceil}$
so that $M^{(k)} \in \mathbb{C}^{2\chi\times2\chi}$. 
It is reasonable to assume that $\chi$ is much smaller than the global Hilbert space dimension $2^n$, owing to the compression of bond dimensions.
Thus, each $M^{(k)}$ can be handled classically as a dense matrix and an exact $(\beta_k, 1)$ block-encoding of $M^{(k)}$ is given by Halmos dilation as follows.
\begin{equation}
    U^{(k)} =
    \begin{pmatrix}
        M^{(k)} / \beta_k & \sqrt{I-M^{(k)} (M^{(k)})^\dagger / \beta_k^2} \\
        \sqrt{I - (M^{(k)})^\dagger M^{(k)} / \beta_k^2} & - (M^{(k)})^\dagger / \beta_k
    \end{pmatrix},
    \label{eq:halmos-dilation}
\end{equation}
where $\beta_k \ge \| M^{(k)} \|$.
The unitary $U^{(k)}$ is a $4 \chi \times 4 \chi$ matrix acting on $2 + \log_2 \chi$ qubits where one is the $k$-th system qubit, another is an ancilla qubit for local dilation, and the others are ancilla qubits for handling bond dimensions.
When the bond dimension $\chi$ is sufficiently small, $U^{(k)}$ can be constructed classically and compiled into a quantum circuit using a unitary synthesis, such as the quantum Shannon decomposition~\cite{shende2006synthesis}. 
This requires $\mathcal{O}(\chi^2)$ single- and two-qubit gates per local unitary $U^{(k)}$. 
Since an MPO is the product of its local tensors, the multiplicative formula for block-encodings~\cite[Lemma~53]{gilyen2019quantum} allows the full block-encoding of the MPO to be constructed by sequentially applying $n$ local unitaries.
Hence the total gate complexity is $\mathcal{O}(n \bar{\chi}^2)$, where $\bar{\chi}$ denotes the maximum padded bond dimension $\bar{\chi} := 2^{\lceil \log_2 \max_k \chi_k \rceil}$.

The full block-encoding of the resulting MPO has a subnormalization factor $\alpha = \prod_{k=1}^{n}\beta_k$ and ancilla qubits $a = n + \log_2 \bar{\chi}$ where $n = n_1 + n_2 + n_3$.
A major drawback of this construction is that the subnormalization factor may grow exponentially with the number of sites, i.e., the system qubits, potentially undermining the efficiency of subsequent quantum algorithms. 
To alleviate this growth, we exploit the gauge freedom of MPO to reduce the local norms $\beta_k$ in the subsequent section.

\subsection{Gauge optimization for reducing block-encoding subnormalization}
\label{sec:gauge_optimization}

An MPO representation of a given operator is not unique, and different representations may yield different subnormalization factors in the block-encoding construction described in the previous subsection. 
We exploit this freedom to reduce the subnormalization factor while preserving the operator represented by the MPO.
For any invertible matrix $G_k \in\mathbb{C}^{\chi_k\times\chi_k}$, an MPO admits the gauge transformation:
\begin{center}
\begin{tikzpicture}[
    tensor/.style={
        draw,
        circle,
        minimum size=10mm,
        inner sep=0pt
    }
]

\node[tensor] (Ab1) at (0,0) {$A^{(k)}$};
\node[tensor] (Ab2) at (2,0) {$A^{(k+1)}$};
\node         at (3,0) {$=$};

\draw (Ab1.east) -- node[above] {$\gamma_k$} (Ab2.west);

\draw (Ab1.north) -- node[right] {$t_k$} ++(0,0.8);
\draw (Ab2.north) -- node[right] {$t_{k+1}$} ++(0,0.8);
\draw (Ab1.south) -- node[right] {$s_k$} ++(0,-0.8);
\draw (Ab2.south) -- node[right] {$s_{k+1}$} ++(0,-0.8);

\node[tensor] (rAb1) at (4,0) {$A^{(k)}$};
\node[tensor] (rG) at (6,0) {$G_k$};
\node[tensor] (rGinv) at (8,0) {$G_k^{-1}$};
\node[tensor] (rAb2) at (10,0) {$A^{(k+1)}$};

\draw (rAb1.east) -- node[above] {$\gamma_k$} (rG.west);
\draw (rG.east) -- node[above] {$\gamma'_k$} (rGinv.west);
\draw (rGinv.east) -- node[above] {$\gamma''_k$} (rAb2.west);

\draw (rAb1.north) -- node[right] {$t_k$} ++(0,0.8);
\draw (rAb2.north) -- node[right] {$t_{k+1}$} ++(0,0.8);
\draw (rAb1.south) -- node[right] {$s_k$} ++(0,-0.8);
\draw (rAb2.south) -- node[right] {$s_{k+1}$} ++(0,-0.8);

\end{tikzpicture}
\end{center}
Because the MPOs considered here are diagonal in the physical indices, we consider the local diagonal blocks $\Lambda^{(k,b)}$ whose entries are defined as
\begin{equation}
    \Lambda^{(k,b)}_{\gamma_{k-1},\gamma_k} := A^{(k)}_{\gamma_{k-1},\gamma_k,b,b},\qquad b\in\{0,1\}.
    \label{eq:diag-block}
\end{equation}
Then, the local spectral norm relevant to the block-encoding is given as
\begin{equation}
    \beta_k = \max_{b\in\{0,1\}}\|\Lambda^{(k, b)}\|,
    \label{eq:site-gamma}
\end{equation}
where $\| \cdot \|$ denotes the operator norm. 
The gauge transformation is represented as
\begin{equation}
    \Lambda^{(k,b)} \rightarrow \Lambda^{(k,b)} G_k,\qquad
    \Lambda^{(k+1,b)}\rightarrow G_k^{-1} \Lambda^{(k+1,b)}.
    \label{eq:gauge-transform}
\end{equation}

To minimize the subnormalization constant of the block-encoding, we consider the following problem:
\begin{equation}
    \alpha^\star
    :=\inf_{G}\alpha(G),
    \qquad
    \alpha(G)=\prod_{k=1}^{n} \beta_k(G),
    \label{eq:gauge-objective}
\end{equation}
where $G:=\{G_k\}_{k=1}^{n-1}$ denotes the set of all gauges and $\beta_k(G)$ denotes the minimum normalization factor required for the local unitary dilation at site $k$ after the gauge transformation, given by
\begin{equation}
    \beta_k(G)
    :=
    \max_{b\in\{0,1\}}
    \left\|
    G_{k-1}^{-1}\Lambda^{(k,b)}G_k
    \right\|.
\end{equation}
Since the MPOs considered in this work have real-valued local tensors, we restrict the above gauge optimization to real invertible gauges.
To solve this problem, we introduce a convex formulation.
Using the equivalence $\| M \| \leq c$ if and only if $M M^\top \preceq c^2 I$ for $c \geq 0$ and a matrix $M$, we obtain
\begin{align}
    &G_{k-1}^{-1}\Lambda^{(k,b)}G_kG_k^\top
    \left( \Lambda^{(k,b)}\right)^\top G_{k-1}^{-\top}
    \preceq \beta_k(G)^2 I_{\chi_{k-1}},
    \qquad b\in\{0,1\},
\end{align}
where $\preceq$ denotes the positive-semidefinite order.
Applying a congruence transformation with $G_{k-1}$ yields
\begin{equation}
    \Lambda^{(k,b)}G_k G_k^\top
    \left(\Lambda^{(k,b)}\right)^\top
    \preceq \beta_k(G)^2 G_{k-1} G_{k-1}^\top.
    \label{eq:gauge-norm-inequality}
\end{equation}
Let $H_k$ denote auxiliary symmetric matrices defined as
\begin{equation}
    H_k:=\left(\prod_{j=k+1}^{n}\beta_j(G)^2\right)
    G_kG_k^\top, \qquad k=0,\ldots,n,
    \label{eq:gauge-to-metric}
\end{equation}
where we define the boundary gauges $G_0=G_n=1$ and the empty product is defined as unity.
Multiplying Eq.~\eqref{eq:gauge-norm-inequality} by $\prod_{j=k+1}^{n}\beta_j(G)^2$ gives
\begin{align}
    &\Lambda^{(k,b)}H_k \left( \Lambda^{(k,b)} \right)^\top
    \preceq
    \left(\prod_{j=k}^{n}\beta_j(G)^2\right)
    G_{k-1}G_{k-1}^{\mathsf T}=H_{k-1}.
    \label{eq:gauge-metric-inequality}
\end{align}
In particular, the boundary conditions $G_0=G_n=1$ imply
\begin{equation}
    H_0=\prod_{j=1}^{n}\beta_j(G)^2=\alpha(G)^2,
    \qquad H_n=1.
\end{equation}
Thus, the squared subnormalization factor $\alpha(G)^2$ corresponds to $H_0$, and the constraints are linear matrix inequalities.
Then, we obtain semidefinite programming (SDP), as follows.
\begin{equation}
\begin{aligned}
    \underset{H_0,H_1,\ldots,H_{n-1}}{\operatorname{minimize}}
    \quad & H_0 \\
    \text{subject to}\quad
    & H_0 \geq0,\qquad H_n=1, \\
    & H_k\succeq0,\qquad k=1,\ldots,n-1, \\
    & H_{k-1} - \Lambda^{(k,b)}H_k\left(\Lambda^{(k,b)}\right)^\top
      \succeq 0, \qquad k=1,\ldots,n,\quad b\in\{0,1\}.
\end{aligned}
\label{eq:chain-gauge-sdp}
\end{equation}
Since the map $H_k\mapsto\Lambda^{(k,b)}H_k(\Lambda^{(k,b)})^{\mathsf T}$ is linear
in $H_k$, the affine matrix inequalities define a convex SDP.
The equivalence between the SDP and the original gauge optimization problem is established by Theorem~\ref{thm:gauge_optimization_optimality}.

\begin{thm}[Global optimality of gauge optimization]
    \label{thm:gauge_optimization_optimality}
    Let $H_0^\star$ be the infimum of the objective in Eq.~\eqref{eq:chain-gauge-sdp}, and let $\alpha^\star$
    be the infimum of the subnormalization factor over
    all invertible real gauges in Eq.~\eqref{eq:gauge-objective}.
    For a fixed nonzero MPO with real-valued local tensors that are diagonal in the physical indices, we have
    \begin{equation}
        \alpha^\star=\sqrt{H_0^\star}.
        \label{eq:gauge-sdp-equivalence}
    \end{equation}
    If the SDP admits an optimal solution with $H_k^\star\succ0$ for all $k=1,\ldots,n-1$, the recovered gauges $G_k^\star=(H_k^\star)^{1/2}$ for $k=1,\ldots,n-1$ achieve the globally optimal subnormalization factor, i.e., $\alpha(G^\star)=\alpha^\star$.
    Even in the absence of such a positive-definite optimal solution, gauges recovered from positive-definite feasible solutions can approach $\alpha^\star$ arbitrarily closely.
\end{thm}

The proof is provided in Appendix~\ref{app:gauge_optimality}.
We solve the SDP using a matrix-free implementation of the primal--dual hybrid gradient (PDHG) method~\cite{chambolle2011first}.
By exploiting the chain structure of the SDP, the constraint operator and its adjoint can be
evaluated through local matrix products without assembling the global SDP coefficient matrix.
This reduces the memory requirement to $\mathcal{O}(n\chi_{\max}^2)$, with a computational cost of $\mathcal{O}(n\chi_{\max}^3)$ per iteration, where $\chi_{\max}=\max_k\chi_k$.
Our PDHG implementation also provides upper and lower bounds on $\alpha^\star$ from the primal and dual variables, respectively, allowing us to quantify the optimality gap of the recovered gauges.
The implementation details are provided in Appendix~\ref{app:matrix-free-gauge-sdp}.
The optimized MPO represents exactly the same operator as the original MPO before optimization, while potentially reducing the subnormalization factor, i.e., improving the success amplitude of the block-encoding.

\section{Numerical Results} \label{sec:results}

Here, we numerically evaluate the proposed framework in two stages. 
First, using representative geometries, we investigate the dependency of geometrical representation on polynomial degrees, low-rank approximation of Chebyshev coefficient tensors, and effects of bond dimension and gauge optimization. 
Second, we demonstrate the applicability of the framework to a more complex geometry using multipatch approximation. 

In all examples, geometries were prepared as STL files, which were loaded using the Python library \texttt{trimesh}.
MPO construction and calculation were performed with \texttt{quimb}~\cite{Gray2018}. 
After each MPO addition or multiplication, SVD-based compression was performed by discarding singular values such that the ratio of the sum of squared discarded singular values to the sum of all squared singular values, i.e., the relative squared Frobenius-norm error, did not exceed $10^{-12}$.
This compression was implemented in \texttt{quimb} by setting the compression parameters \texttt{cutoff\_mode='rsum2'} and \texttt{cutoff=1e-12}.
The upper bound of the maximum bond dimension was set to $100$ unless specified otherwise.
For gauge optimization, we employ full real symmetric matrices and use the matrix-free PDHG implementation detailed in Appendix~\ref{app:matrix-free-gauge-sdp}.
We set the maximum number of PDHG iterations to $10000$ unless otherwise specified.
We also set the convergence tolerance for the relative optimality gap to $10^{-2}$, meaning that the optimization terminates if the relative optimality gap $g := \alpha_\mathrm{U} / \alpha_\mathrm{L} - 1$ falls below $10^{-2}$, where $\alpha_\mathrm{U}$ and $\alpha_\mathrm{L}$ are the upper and lower bounds on the subnormalization constant, respectively.

\subsection{Systematic evaluation using representative geometries}

Here, we validate the proposed framework for several representative geometries, the sphere, torus, and cube, by approximating their SDFs with MPOs. 
Geometries were fitted on $B=[-1.5,1.5]^3$ using one patch.

\subsubsection{Effect of polynomial degree}
\label{sec:elementary-results}

We first investigate how the polynomial degree affects geometric accuracy and the resource requirements of the resulting block-encoding.
The domain was discretized using a $32 \times 32 \times 32$ grid, which requires five qubits for each coordinate, resulting in 15 system qubits in total. 
The polynomial degrees were set to either $d=d_1=d_2=d_3=10$ or $20$.

\begin{table}[t]
    \centering
    \small
    \setlength{\tabcolsep}{3.5pt}
    \begin{tabular}{lrrrrrrrr}
        \hline
        Geometry & $d$ & $\epsilon_{\mathrm{poly}} / L$ & $\epsilon_{\mathrm{MPO}} / L$ & $\chi_{\max}$ & $\alpha_{\mathrm{before}}$ & $\alpha_{\mathrm{after}}$ & $a$ & $g$ \\
        \hline
        Sphere & 10 & $2.82\!\times\!10^{-2}$ & $1.38\!\times\!10^{-5}$ & 24 & 45.05 & 1.85 & 20 & $<10^{-2}$ \\
        Torus  & 10 & $2.91\!\times\!10^{-2}$ & $1.59\!\times\!10^{-5}$ & 24 & 51.91 & 1.82 & 20 & $<10^{-2}$ \\
        Torus  & 20 & $1.76\!\times\!10^{-2}$ & $3.85\!\times\!10^{-5}$ & 40 & 51.24 & 1.84 & 21 & $1.69 \times 10^{-2}$ \\
        Cube   & 10 & $3.02\!\times\!10^{-2}$ & $9.94\!\times\!10^{-6}$ & 22 & 29.62 & 1.53 & 20 & $<10^{-2}$ \\
        Cube   & 20 & $1.42\!\times\!10^{-2}$ & $1.56\!\times\!10^{-5}$ & 34 & 29.82 & 1.53 & 21 & $1.06 \times 10^{-2}$\\
        \hline
    \end{tabular}
    \caption{Results of the block-encoding construction of the SDF operator on a $32 \times 32 \times 32$ grid. Here $d=d_1=d_2=d_3$, $\epsilon_{\mathrm{poly}}$ represents the polynomial approximation error, $\epsilon_{\mathrm{MPO}}$ is the compression error of MPOs, $L=3$ is the characteristic length of the computational domain, $\chi_{\max}$ is the maximum bond dimension, $\alpha$ is the subnormalization constant before or after gauge optimization, $a$ is the number of ancilla qubits, and $g$ is the relative optimality gap.}
    \label{tab:elementary-results}
\end{table}

Table~\ref{tab:elementary-results} lists the results of the proposed framework applied for representative geometries.
$\epsilon_{\mathrm{poly}}$ represents the polynomial approximation error, i.e., the largest absolute difference between the original SDF and its polynomial approximation, evaluated on a $(2d+1)^3$ Chebyshev--Lobatto grid.
$\epsilon_{\mathrm{MPO}}$ indicates the compression error of MPOs, that is, the operator norm of the difference between the polynomially approximate SDF operator and constructed MPO.
Both errors are normalized by the characteristic length $L=3$ because the magnitude of an SDF depends on the length scale of the computational domain.
$\chi_\mathrm{max}$ is the maximum bond dimension, $\alpha$ is the subnormalization of block-encoding before or after gauge optimization, and $a$ is the number of ancilla qubits.
As shown in the table, increasing the polynomial degree decreases the polynomial approximation error $\epsilon_\mathrm{poly}$ for both the torus and cube, while increasing their maximum bond dimensions from 24 to 40 and from 22 to 34, respectively. 
The compression errors are much smaller than the polynomial approximation errors. 
This observation suggests that polynomial approximation dominates the overall error of constructing block-encoding.
Since the maximum bond dimension required to exactly represent a diagonal operator on 15 qubits is $2^{\lfloor 15 / 2\rfloor}$, the table also shows that these SDFs for representative geometries can be represented using comparatively small bond dimensions.
We also observe that increasing the polynomial degree does not substantially increase the subnormalization factor.
Gauge optimization significantly reduces the subnormalization $\alpha$ in these cases. 
The block-encoding circuits have 35 or 36 total qubits, depending on the qubits for bond register.

\begin{figure*}[t]
    \centering
    \subfloat[]{\includegraphics[width=0.35\textwidth]{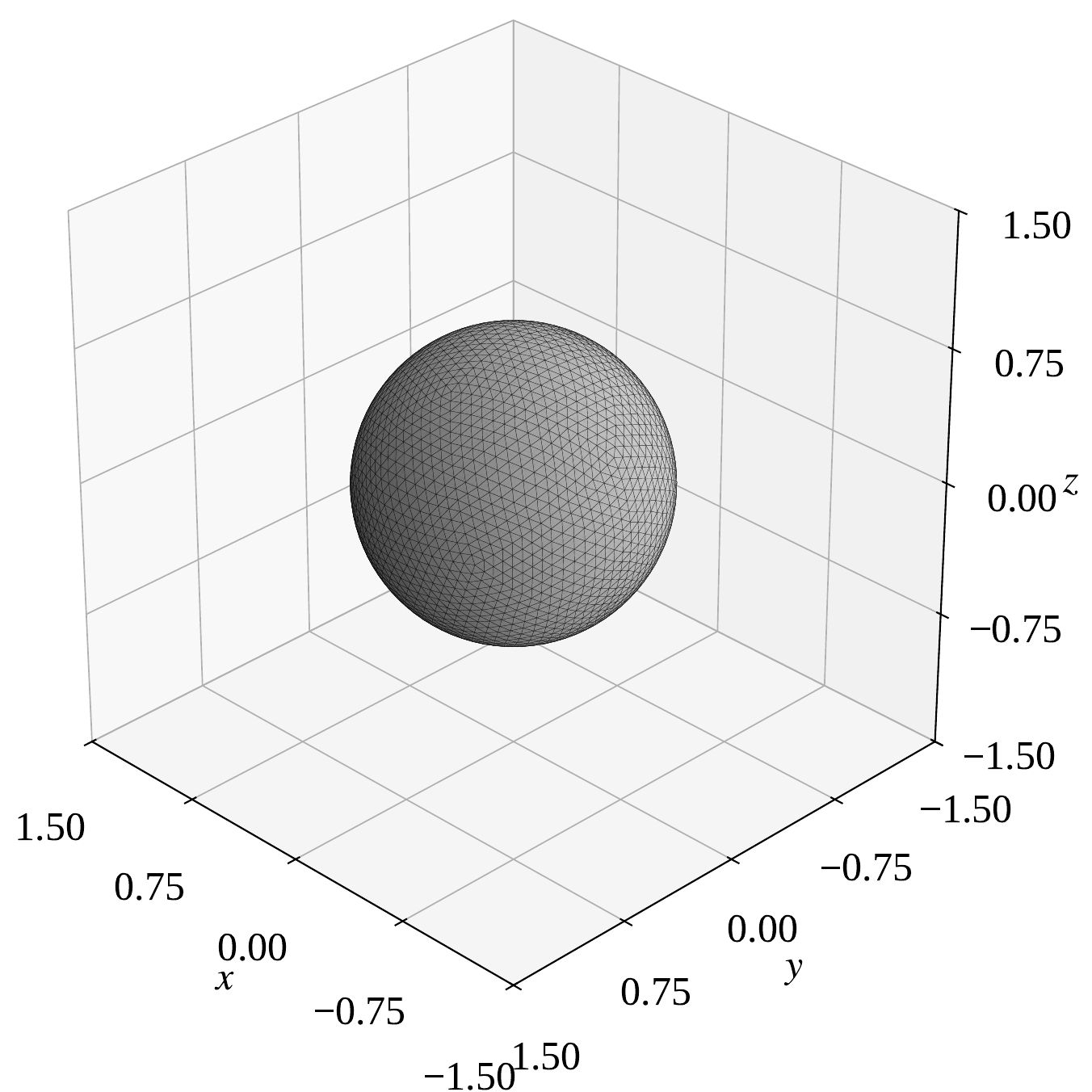}}
    \subfloat[]{\includegraphics[width=0.35\textwidth]{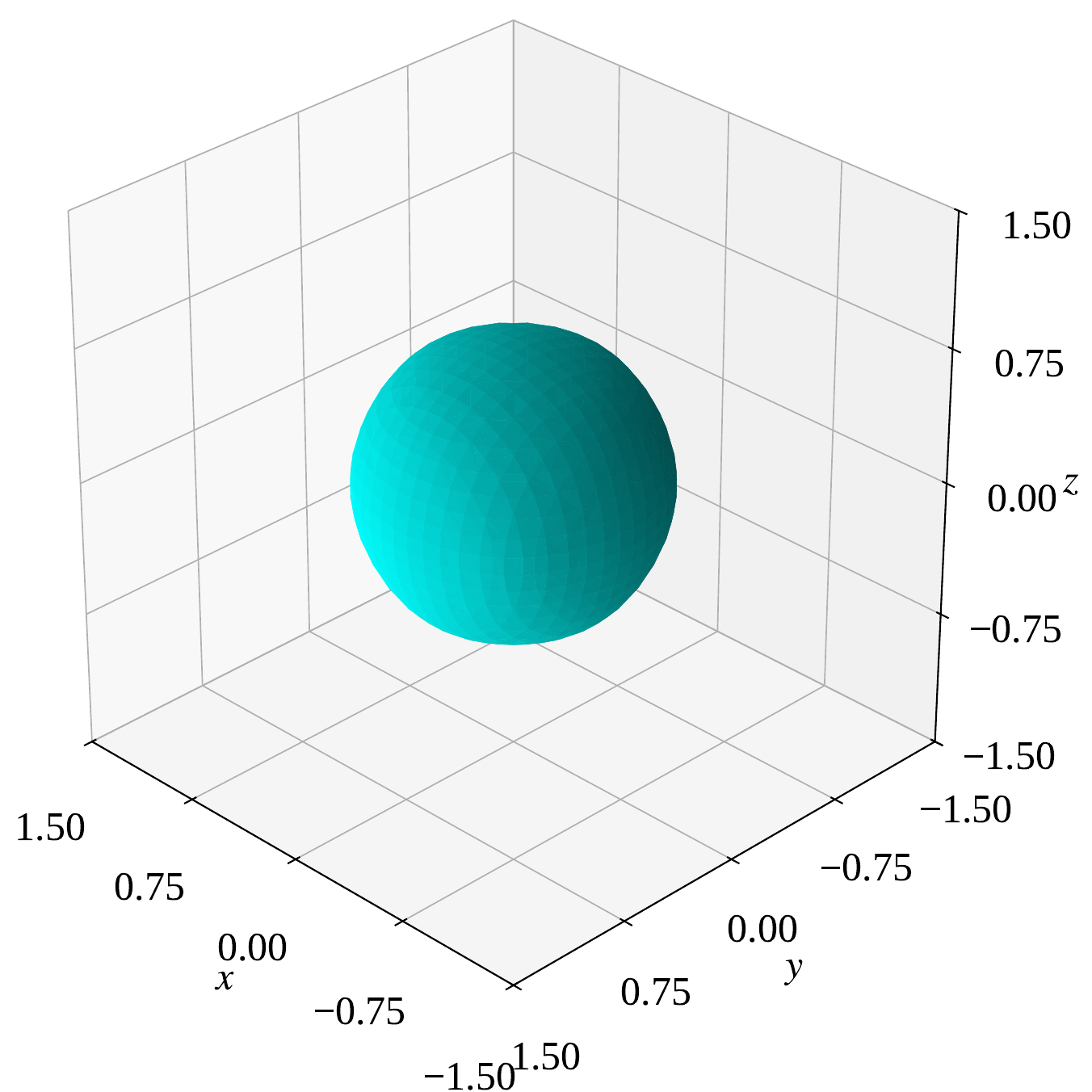}}
    \caption{(a) Spherical geometry provided in STL format, and (b) zero level set of its SDF approximated by MPO.}
    \label{fig:sphere}
\end{figure*}

Figure~\ref{fig:sphere} shows the spherical geometry with radius of 0.8 provided in STL format and the zero level set of its SDF operator approximated by MPO.
This figure clearly shows that MPO representation correctly reproduces the spherical boundary.

\begin{figure*}[t]
    \centering
    \subfloat[]{\includegraphics[width=0.33\textwidth]{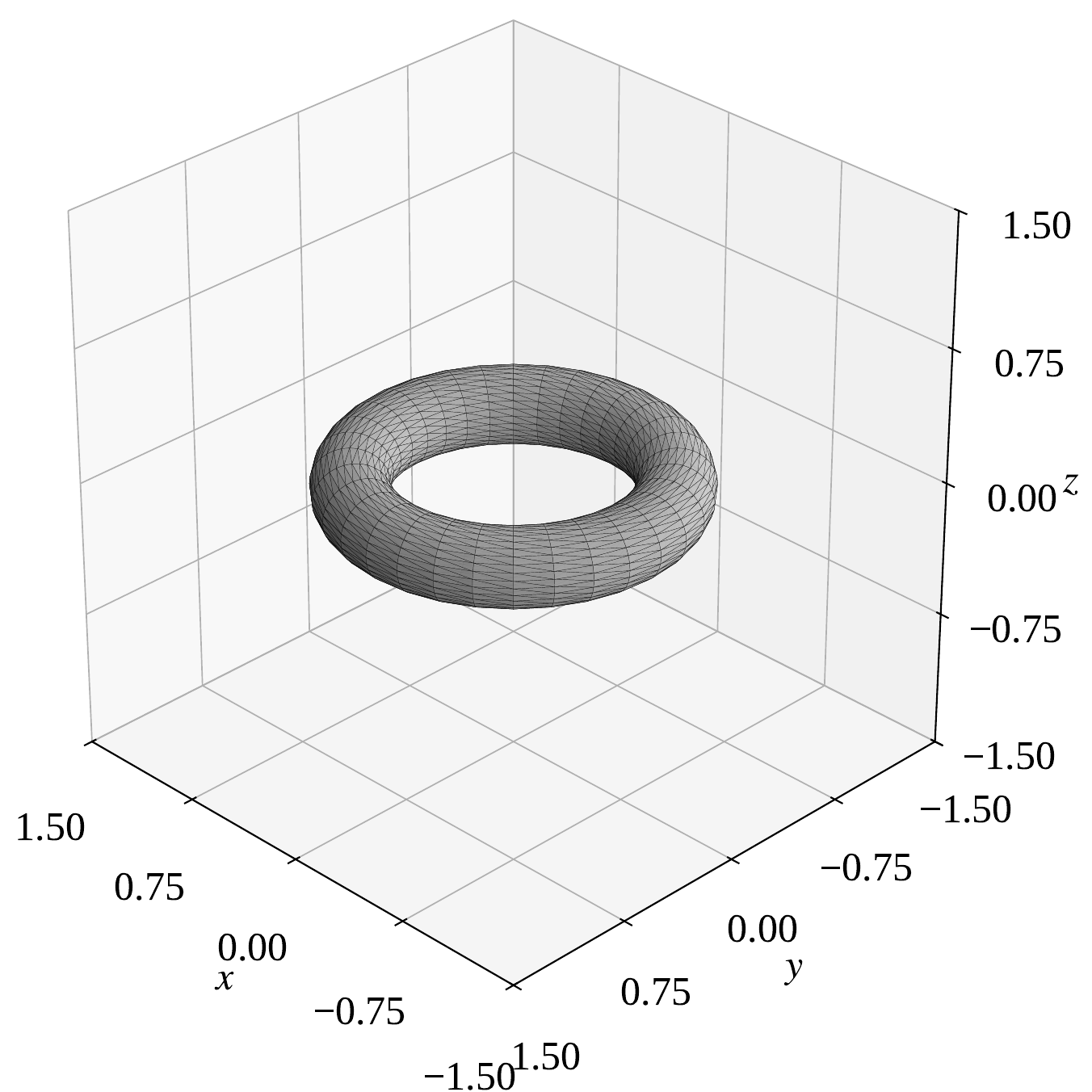}}
    \subfloat[]{\includegraphics[width=0.33\textwidth]{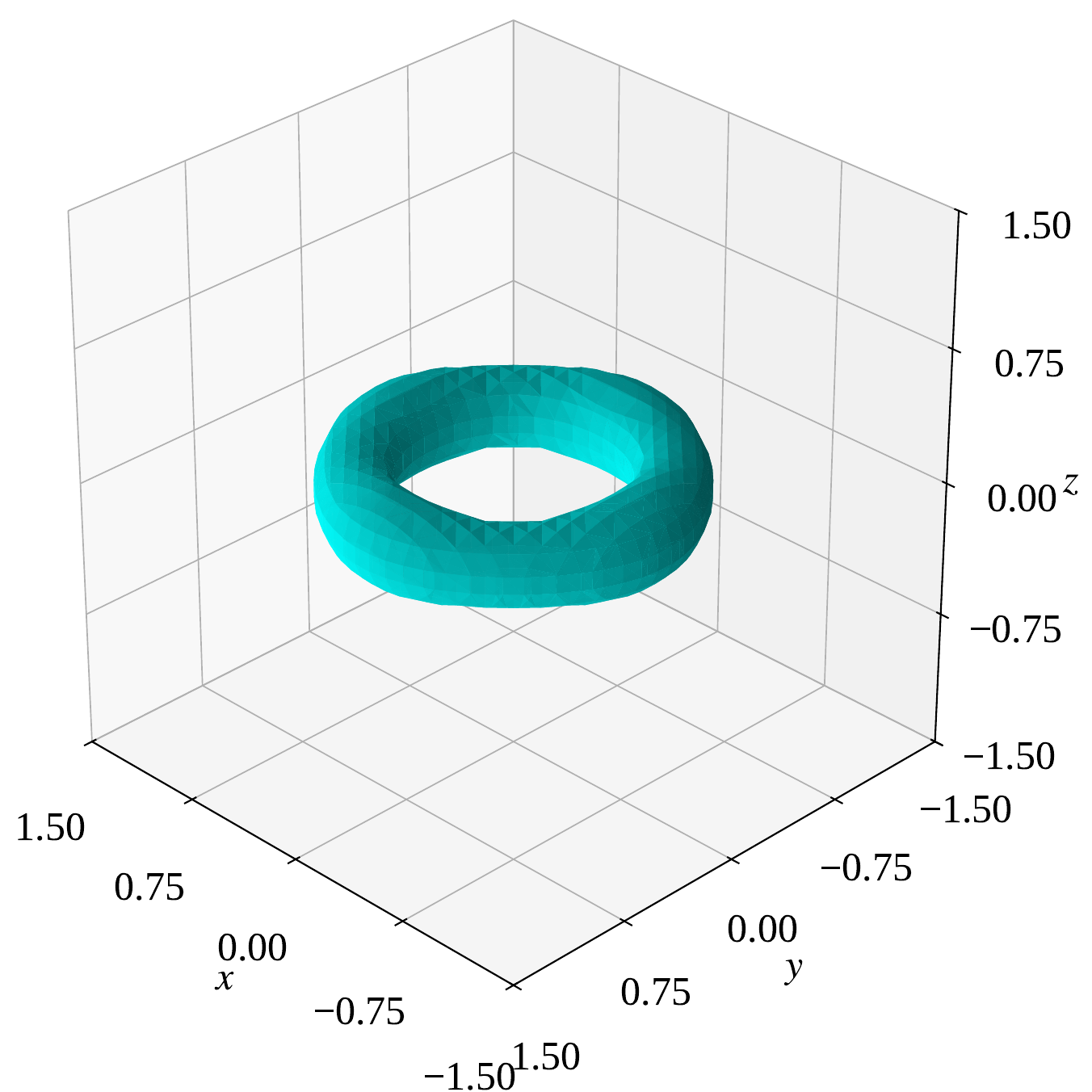}}
    \subfloat[]{\includegraphics[width=0.33\textwidth]{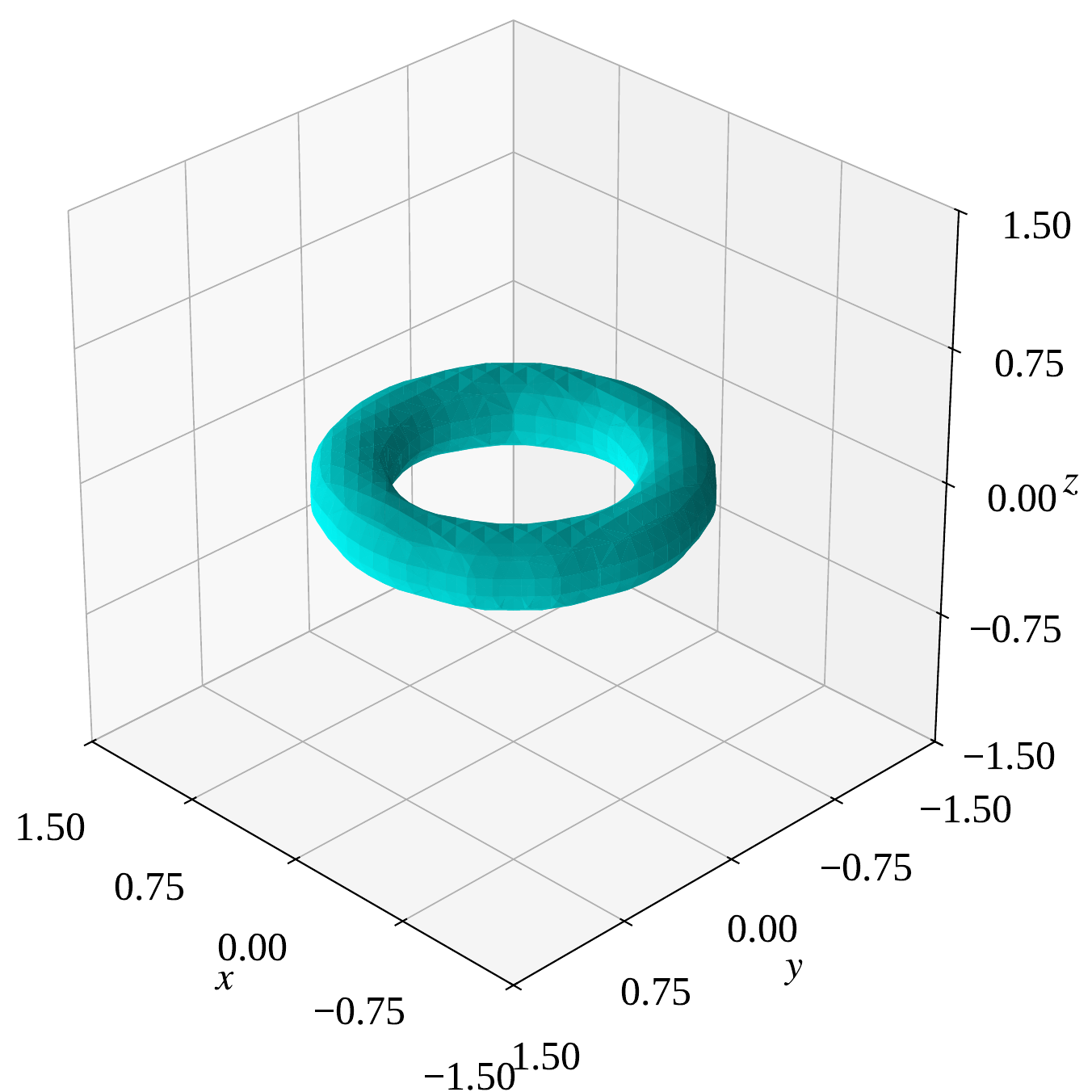}}
    \caption{(a) Toroidal geometry provided in STL format, and zero level set of its SDF approximated by MPO using (b) $d_1=d_2=d_3=10$ and (c) $d_1=d_2=d_3=20$.}
    \label{fig:torus}
\end{figure*}

Figure~\ref{fig:torus} shows the toroidal geometry with major and minor radii of 0.8 and 0.2, respectively, and the zero level sets of its SDF operator approximated by MPO using $d_1=d_2=d_3=10$ or $d_1=d_2=d_3=20$.
Figure~\ref{fig:torus}(b) shows that the reconstructed boundary exhibits visible oscillations and deviates from the original torus, while Fig.~\ref{fig:torus}(c) indicates that increasing the polynomial degree substantially improves the geometric fidelity.

\begin{figure*}[t]
    \centering
    \subfloat[]{\includegraphics[width=0.33\textwidth]{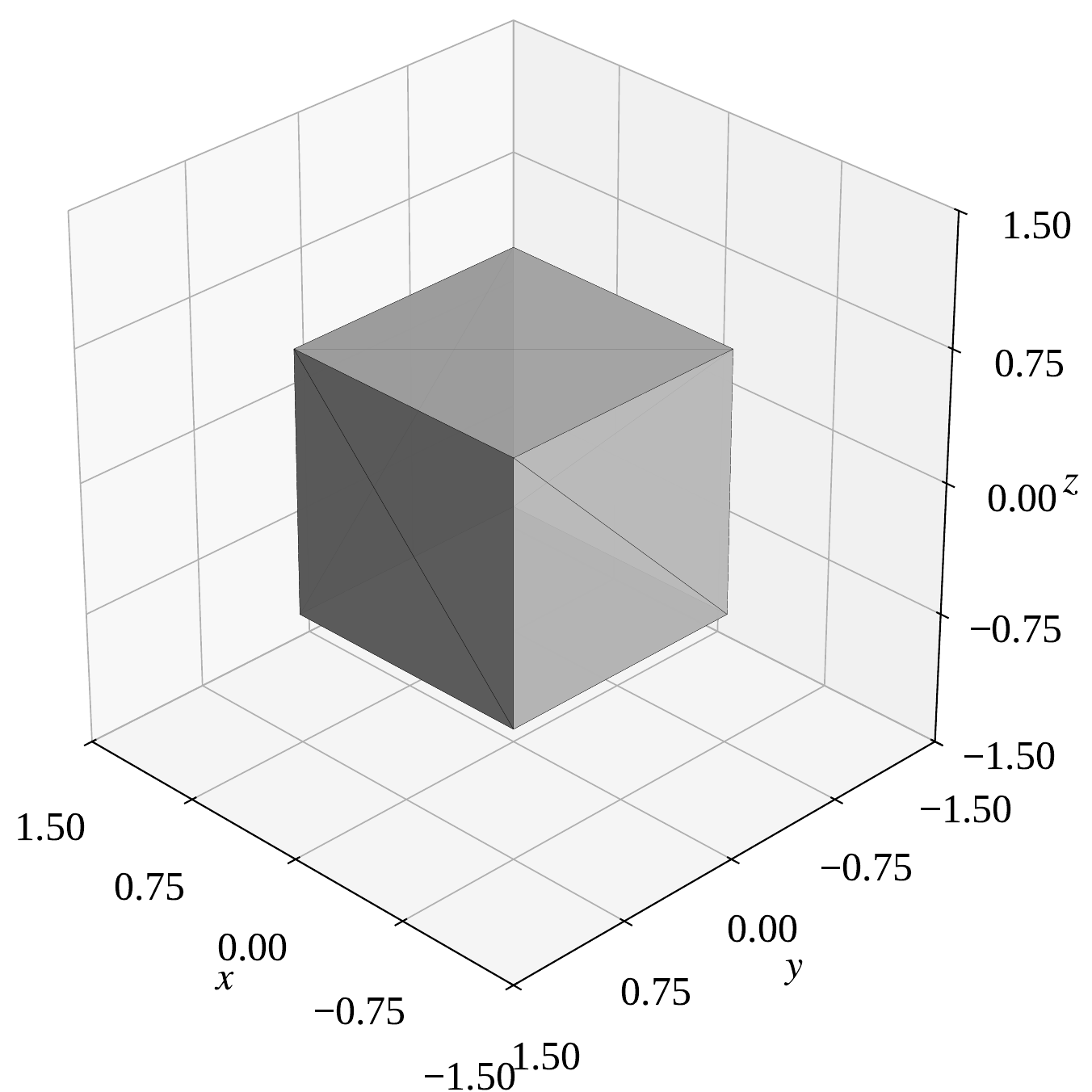}}
    \subfloat[]{\includegraphics[width=0.33\textwidth]{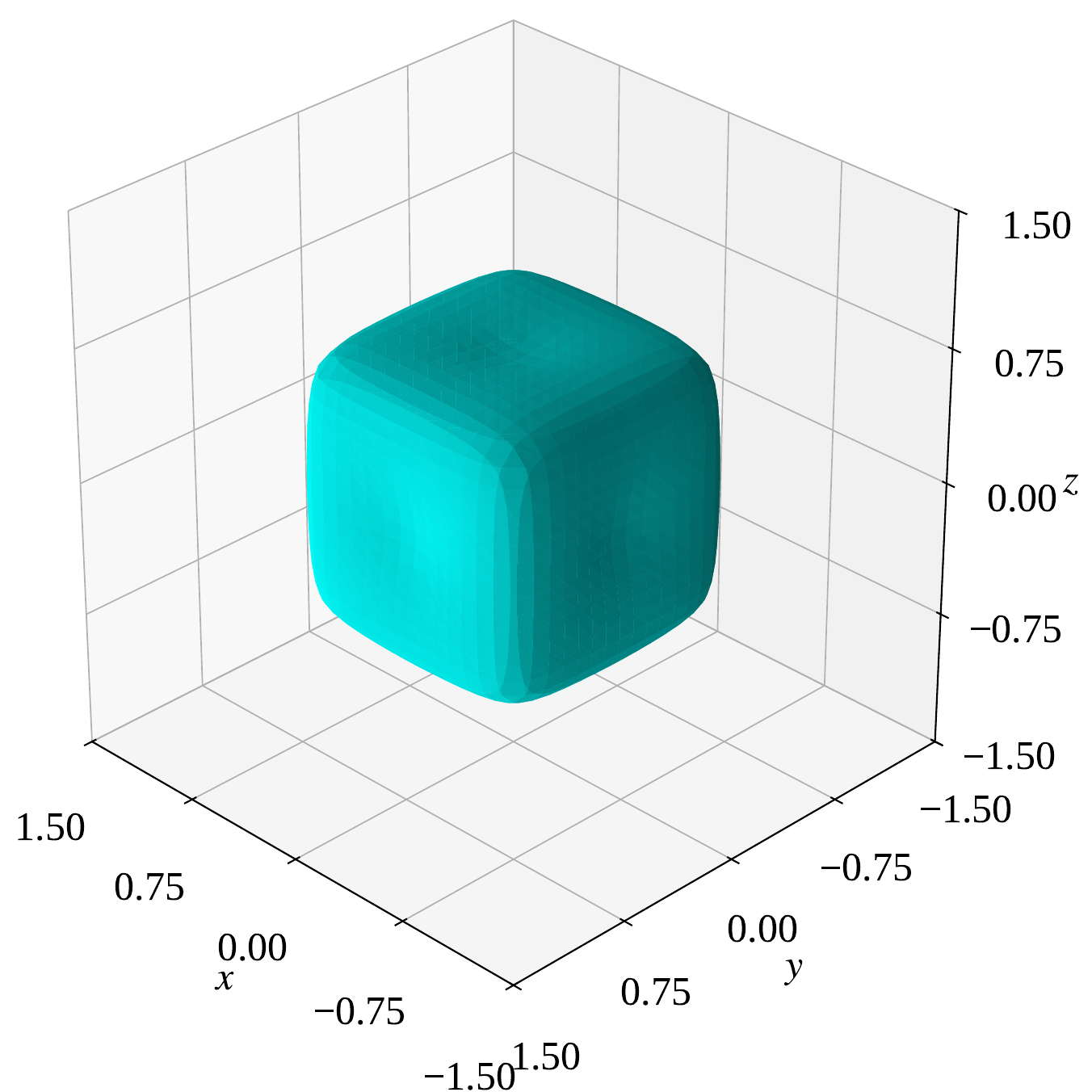}}
    \subfloat[]{\includegraphics[width=0.33\textwidth]{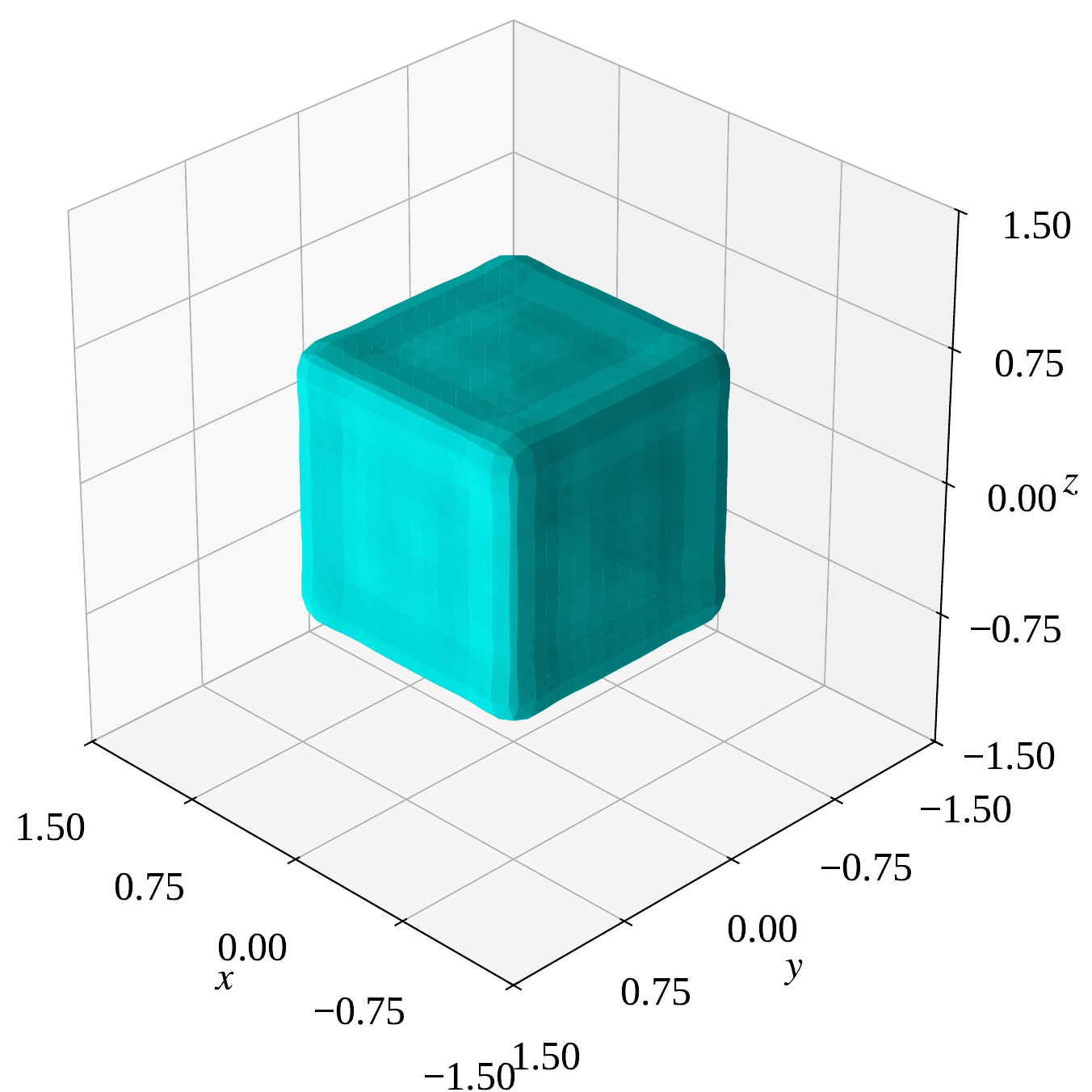}}
    \caption{(a) Cubic geometry provided in STL format, and zero level set of its SDF approximated by MPO using (b) $d_1=d_2=d_3=10$ and (c) $d_1=d_2=d_3=20$.}
    \label{fig:cube}
\end{figure*}

Figure~\ref{fig:cube} shows the cubic geometry with side length of 1.5 and the zero level sets of its SDF operator approximated by MPO using $d_1=d_2=d_3=10$ or $d_1=d_2=d_3=20$.
The zero level set shown in Fig.~\ref{fig:cube}(b) has rounded boundaries due to the low-degree approximation, while increasing the polynomial degrees yields the more accurate cubic geometry, confirming that increasing the polynomial degree improves the shape representation.

\subsubsection{Effect of low-rank approximation of Chebyshev coefficients}
\label{sec:lowrank-results}

For the torus and cube with $d_1=d_2=d_3=20$ approximation, we additionally applied Tucker decomposition to the $21 \times 21 \times 21$ coefficient tensor with relative Frobenius norm error $10^{-2}$. 
The other settings were the same as in the previous cases.

\begin{table}[t]
    \centering
    \small
    \setlength{\tabcolsep}{4pt}
    \begin{tabular}{lrrrrrr}
        \hline
        Geometry & \# of terms & $\epsilon_{\mathrm{Tucker}} / L$ & $\chi_{\max}$ & $\alpha_{\mathrm{after}}$ & $a$ & $g$ \\
        \hline
        Torus, full & 9261 & 0 & 40 & 1.84 & 21 & $1.69 \times 10^{-2}$ \\
        Torus, low rank & 75 & $1.30 \times 10^{-2}$ & 20 & 1.82 & 20 & $<10^{-2}$\\
        Cube, full & 9261 & 0 & 34 & 1.53 & 21 & $1.06 \times 10^{-2}$\\
        Cube, low rank & 216 & $3.61 \times 10^{-3}$ & 24 & 1.53 & 20 & $<10^{-2}$ \\
        \hline
    \end{tabular}
    \caption{Comparison between full coefficient tensor and its low-rank approximation.
    Here $\varepsilon_\mathrm{Tucker}$ is the approximation error by the Tucker decomposition, $L=3$ is the characteristic length of the computational domain, $\chi_{\max}$ is the maximum bond dimension, $\alpha_\mathrm{after}$ is the subnormalization constant after gauge optimization, $a$ is the number of ancilla qubits, and $g$ is the relative optimality gap.}
    \label{tab:lowrank-results}
\end{table}

After HOSVD, the remaining mode ranks were $(5,5,3)$ for the torus and $(6,6,6)$ for the cube. 
Table~\ref{tab:lowrank-results} lists the results of constructing block-encoding of the SDF operator using low-rank approximation of the coefficient tensor.
The low-rank approximation of the coefficient tensor reduced the number of terms for constructing MPO from 9261 to 75 for the torus and to 216 for the cube, respectively. 
Owing to this reduction, the maximum bond dimensions decreased from 40 to 20 for the torus and from 34 to 24 for the cube, respectively, which reduced the number of ancillas by one qubit. 
These observations support the effectiveness of using the coefficient structure to simplify MPO assembly without significantly increasing the error.

\subsubsection{Dependencies of the bond dimension and subnormalization on grid resolution}
\begin{figure*}[t]
    \centering
    \includegraphics[width=0.4\textwidth]{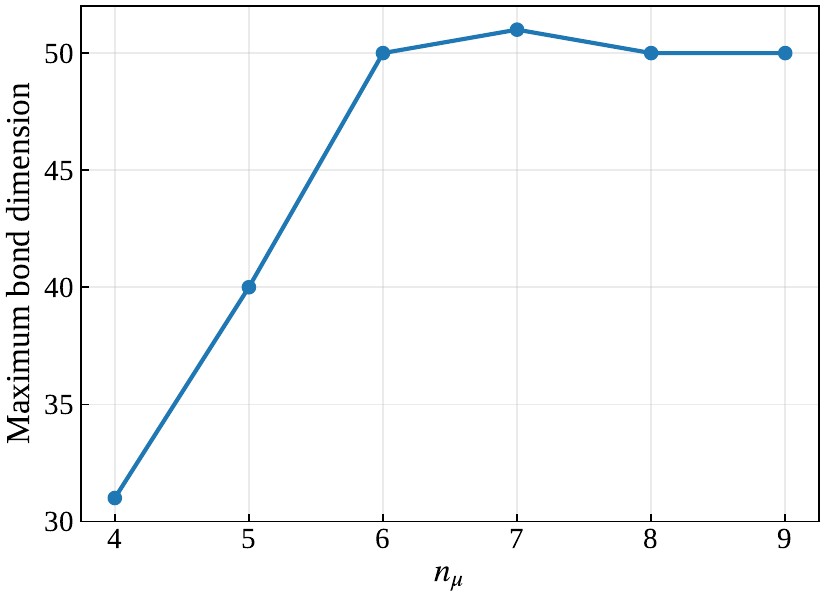}
    \caption{Dependency of the maximum bond dimension on grid resolution for the toroidal geometry.}
    \label{fig:max_bond_torus}
\end{figure*}

We next evaluate the dependencies of the maximum bond dimension and subnormalization constants on the grid resolution. 
Figure~\ref{fig:max_bond_torus} shows the maximum bond dimensions for the torus approximated with $d_1=d_2=d_3=20$. 
The horizontal axis is $n_\mu=n_1=n_2=n_3$, so that the total number of grid points is $2^{3n_\mu}$.
For $n_\mu \ge 6$, corresponding to grids of at least $64 \times 64 \times 64$, the maximum bond dimension remains between 50 and 51 which is below the prescribed upper bound of 100. 
This observation is consistent with Theorem~\ref{thm:exact_mpo_bond}, which provides a sufficient upper bound on the bond dimension that depends on the polynomial degrees and patch decomposition, but not on the grid resolution.
Thus, refining the computational grid does not necessarily require larger bond dimensions for a fixed polynomial geometry representation.
The grid determines the spatial resolution, whereas the bond dimension reflects the complexity of the polynomial representation.
For the present single-patch approximation with $d_1=d_2=d_3=20$, the theoretical bound is $D_{\mathrm{suff}}=(20+1)(20+3)=483$, substantially
larger than the observed maximum bond dimension of approximately $50$.
This discrepancy can be explained in part by the fact that the theoretical bound is sufficient but not necessarily tight, whereas the numerical implementation also discards small nonzero singular
values during SVD-based compression.
For $n_\mu < 6$, we conjecture that the grid is too coarse to resolve the polynomial approximation in a fully manner and thus a smaller bond dimension suffices. 
Once the grid becomes sufficiently fine, the bond dimension is governed primarily by the complexity of the approximated geometry, i.e. the polynomial degree, which is consistent with Theorem~\ref{thm:exact_mpo_bond}.

\begin{figure*}[t]
    \centering
    \includegraphics[width=0.4\textwidth]{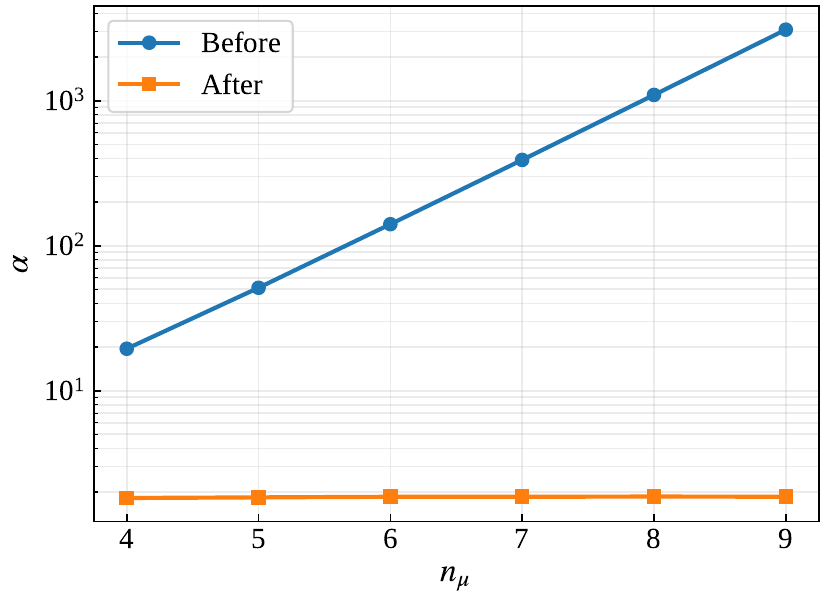}
    \caption{Dependency of the block-encoding normalization factor on grid resolution for the toroidal geometry, before and after MPO gauge optimization.}
    \label{fig:normalization_constant_torus}
\end{figure*}

We now examine the dependency of the block-encoding subnormalization factor on the grid resolution. Figure~\ref{fig:normalization_constant_torus} shows the subnormalization factor before and after gauge optimization for the torus with $d_1=d_2=d_3=20$, using $n_\mu=n_1=n_2=n_3$.
Before gauge optimization, the normalization factor increases rapidly with $n_\mu$, consistent with the possibility of exponential growth predicted for products of local normalization factors~\cite{nibbi2024block}. 
In contrast, we observe that gauge optimization dramatically suppresses the growth, resulting in a nearly constant subnormalization factor across the grid resolutions considered.
Although these numerical results do not provide a theoretical guarantee that exponential growth can be avoided, they clearly demonstrate the effectiveness of gauge optimization in reducing the subnormalization factor.

\subsection{Multipatch encoding of a complex geometry}
\label{sec:benchy-results}

We next investigate the effectiveness of multipatch approximation for encoding a geometrically complex object. A single global polynomial approximation may require high polynomial degrees to accurately represent fine geometric features. To examine whether local polynomial approximations can improve geometric accuracy while keeping the polynomial degree per patch fixed, we consider the benchmark 3D model, \textit{3DBenchy}~\cite{3dbenchy2015}.
Based on the STL file, the bounding box is padded by 10\% of the mesh in each direction, which results in the computational domain $[-35.2, 36.8] \times [-18.6, 18.6] \times [-4.8, 52.8]$ having the characteristic length $L = 72.0$.
We used fixed patch grids $(1,1,1)$, $(2,2,2)$, and $(4,2,4)$, giving 1, 8, and 32 disjoint patches, respectively, where each grid point belonged to exactly one patch.
In each patch, polynomial approximation was performed by $d_1^{(p)} = d_2^{(p)} = d_3^{(p)} = 24$ and the low-rank approximation of the polynomial coefficient tensor was conducted by relative tolerance $10^{-2}$. 
The domain was discretized using a $128 \times 128 \times 128$ grid, corresponding to $n_1 = n_2 = n_3 = 7$ and 21 system qubits.
The allowable maximum bond dimension was set to 400, while the cutoff parameter for discarding small singular values remained $10^{-12}$.
We set the maximum number of PDHG iterations to $50000$.

\begin{figure*}[t]
    \centering
    \subfloat[]{\includegraphics[width=0.32\textwidth]{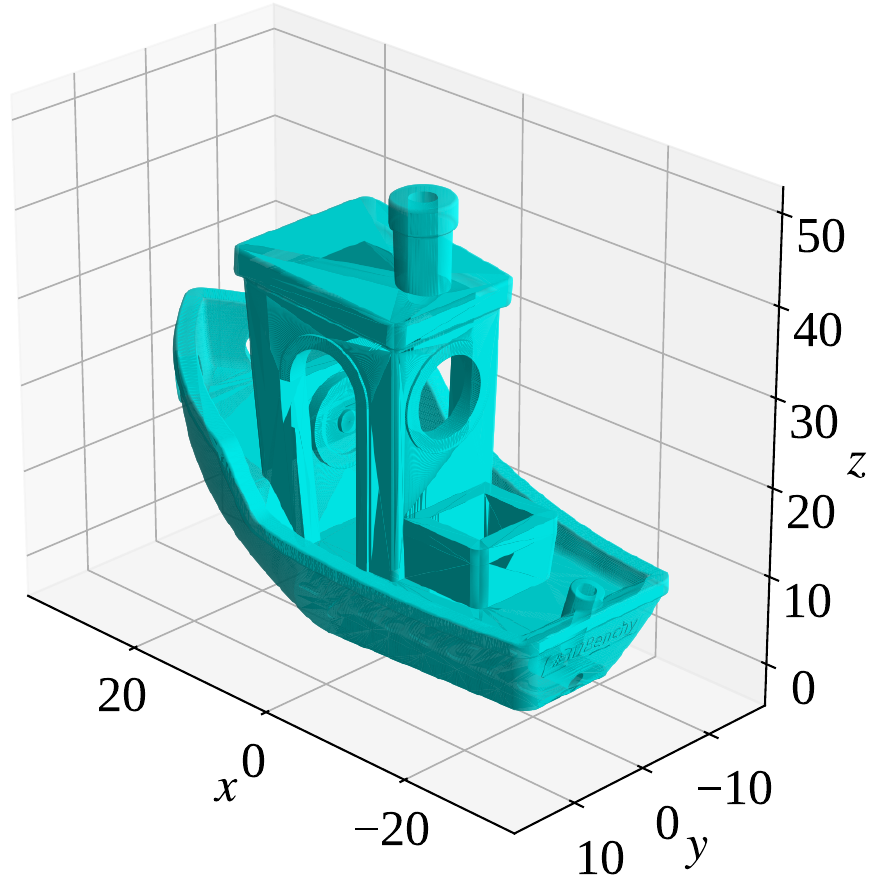}}
    \subfloat[]{\includegraphics[width=0.32\textwidth]{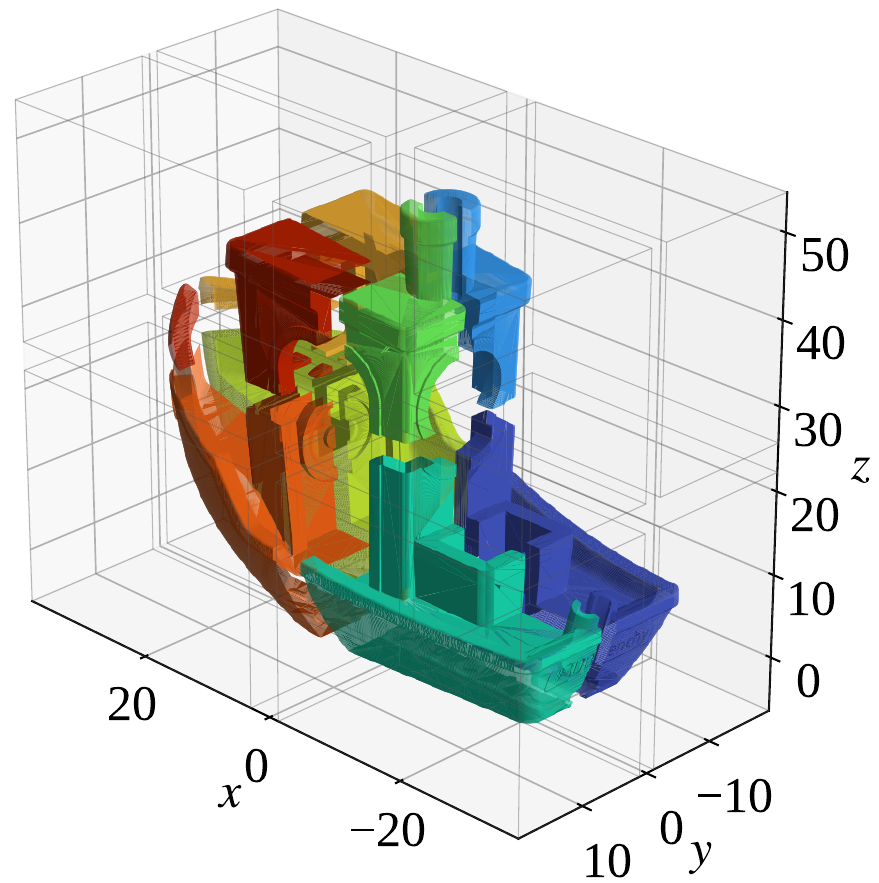}}
    \subfloat[]{\includegraphics[width=0.32\textwidth]{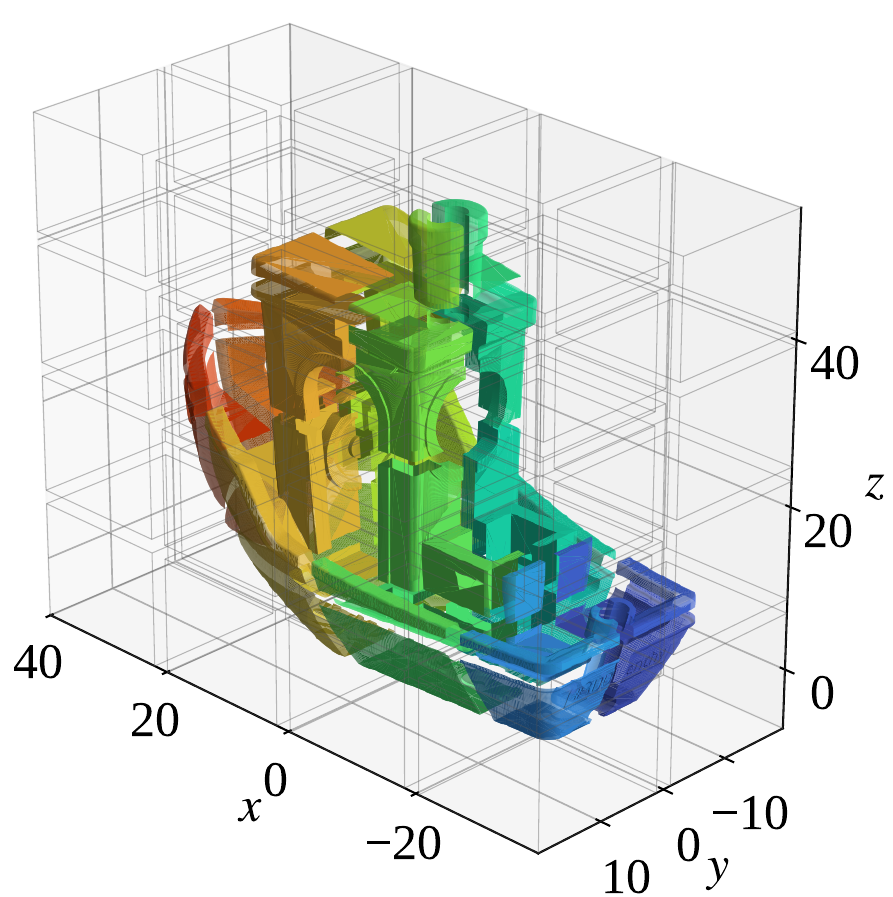}}
    \caption{(a) The 3DBenchy geometry provided in STL format, and its partition into (b) 8 and (c) 32 patches. Adjacent patches are separated in the visualization to show the partition structure.}
    \label{fig:benchy-input}
\end{figure*}

\begin{figure*}[t]
    \centering
    \includegraphics[width=\textwidth]{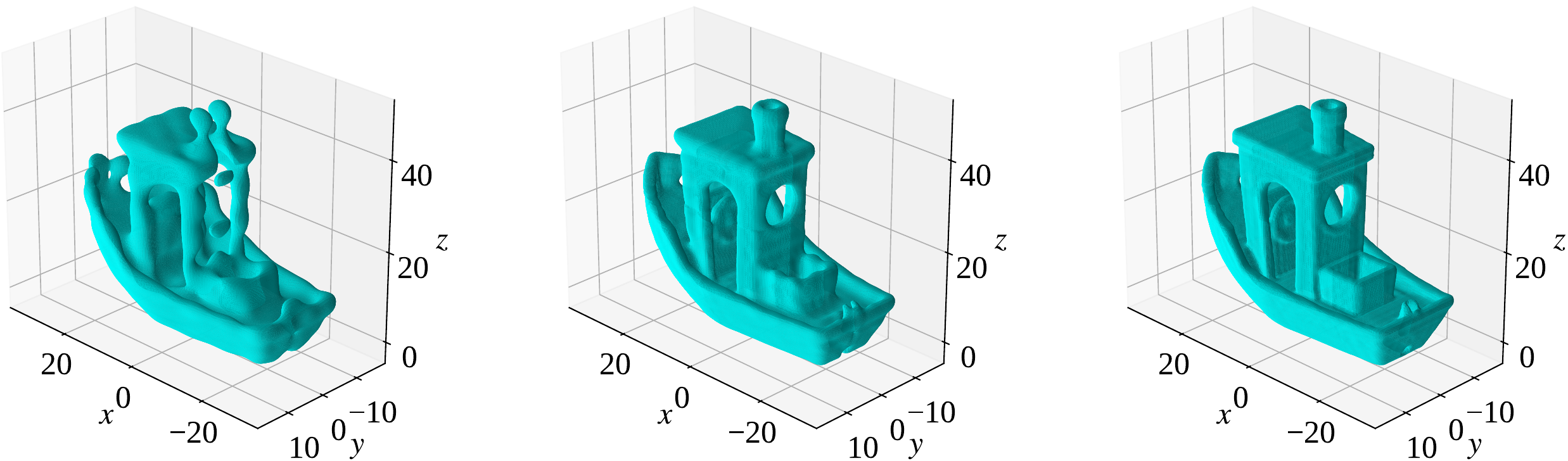}
    \caption{Zero level sets of the SDF approximated by MPOs using 1, 8, and 32 patches, from left to right. 
    Each patch uses $d_1^{(p)}=d_2^{(p)}=d_3^{(p)}=24$.}
    \label{fig:benchy-mpo}
\end{figure*}

Figure~\ref{fig:benchy-input} shows the input geometry and the patch partitions.
The spatial shifts in the partition views are applied only for visualization.
Figure~\ref{fig:benchy-mpo} shows the zero level sets extracted from the constructed MPOs.
The single-patch representation exhibits substantial distortions, whereas increasing the number of patches significantly recovers the cabin openings, chimney, and other geometric features.
The representation using 32 patches reproduces these features more clearly while retaining the same local polynomial degree.

\begin{table}[t]
    \centering
    \small
    \setlength{\tabcolsep}{4pt}
    \begin{tabular}{rrrrrrrr}
        \hline
        Patches & $\epsilon_{\mathrm{poly+Tucker}} / L$ & $\epsilon_{\mathrm{MPO}} / L$ & $\chi_{\max}$ & $\alpha_\mathrm{before}$ & $\alpha_\mathrm{after}$ & $a$ & $g$ \\
        \hline
        1  & $3.20\!\times\!10^{-2}$ & $1.04\!\times\!10^{-5}$ & 129 & $6.58 \times 10^3$ & $34.6$ & $29$ & $< 10^{-2}$ \\
        8  & $1.08\!\times\!10^{-2}$ & $1.01\!\times\!10^{-5}$ & 276 & $7.47 \times 10^3$ & $35.0$ & $30$ & $2.07 \times 10^{-2}$ \\
        32 & $5.44\!\times\!10^{-3}$ & $4.23\!\times\!10^{-5}$ & 400 & $7.36 \times 10^3$ & $35.6$ & $30$ & $3.55 \times 10^{-2}$ \\
        \hline
    \end{tabular}
    \caption{Results for the multipatch approximation of \textit{3DBenchy} on a $128 \times 128 \times 128$ grid.}
    \label{tab:benchy-results}
\end{table}

Table~\ref{tab:benchy-results} lists the results for the three patch partitions.
$\varepsilon_\mathrm{poly+Tucker}$ represents the polynomial and low-rank approximation error, i.e., the largest absolute difference between the original SDF and its approximate value on a $(2d+1)^3$ Chebyshev--Lobatto grid over the entire bounding box.
This error includes both polynomial approximation and coefficient low-rank approximation.
Increasing the number of patches from 1 to 32 reduces $\epsilon_{\mathrm{poly+Tucker}} / L$ from $3.20 \times 10^{-2}$ to $5.44 \times 10^{-3}$. 
This result suggests that local polynomial approximations improve the representation of a detailed geometry while keeping the degree and low-rank approximation tolerance of the coefficient fixed.
Note that the improvement requires more SDF samples for polynomial approximation.
That is, each patch uses $25^3=15625$ fitting points, giving 15625, 125000, and 500000 evaluations for the three cases.
Even for the 32-patch approximation, the number of SDF samples is approximately 24\% of the total number of computational grid points. 
Thus, the multipatch construction improves geometric accuracy while avoiding direct evaluation of the SDF over the entire computational grid.

The maximum bond dimensions are 129, 276, and 400 for 1, 8, and 32 patches, respectively.
The compression errors $\epsilon_{\mathrm{MPO}}$, defined as in the previous examples, are $1.04\times10^{-5}$, $1.01\times10^{-5}$, and $4.23\times10^{-5}$.
The case for 32 patches exhibits a larger compression error because it reaches the prescribed maximum bond dimensions.
Gauge optimization dramatically reduces the subnormalization constant from $6.58 \times 10^3$ to $34.6$, $7.47 \times 10^3$ to $35.0$, $7.36 \times 10^3$ to $35.6$, for 1, 8, and 32 patches, respectively.
Considering that the characteristic length of the system is $L=72.0$ and that the magnitude of the signed distance function is typically on the order of this length, these results suggest that the subnormalization constants after gauge optimization are sufficiently small.
The resulting quantum circuit for block-encoding uses 21 system qubits and 30 ancilla qubits, requiring 51 qubits in total.

These results highlight a trade-off between geometric accuracy and computational resource requirements. 
For a decomposition into $P$ patches with a uniform polynomial degree $d$ in each coordinate direction, the key resource measures are summarized as follows:
\begin{align*}
    \text{Classical:} \quad &
    \underbrace{P(d+1)^3}_{\text{Number of SDF sampling points}}, \qquad
    \underbrace{\mathcal{O}(n \chi_\mathrm{max}^3)}_{\text{Gauge optimization}},
    \\
    \text{Quantum:} \quad &
    \underbrace{\mathcal{O}(n \chi_\mathrm{max}^{2})}_{\text{Block-encoding gate-count bound}},
    \qquad
    \underbrace{\alpha}_{\text{Subnormalization factor}}.
\end{align*}
Increasing the number of patches improves the representation of fine geometric features in the present example while keeping the local polynomial degree fixed. 
However, this improvement comes at the expense of additional SDF evaluations in the classical preprocessing and potentially larger bond dimensions of an MPO, which increase the number of ancilla qubits and the upper bound on the gate count for block-encoding.
Furthermore, the subnormalization factor affects the computational complexity of subsequent quantum algorithms.
Therefore, the patch decomposition and polynomial degrees should be chosen by balancing geometric accuracy against both classical and quantum computational costs.

\section{Conclusion} \label{sec:conclusion}
We developed a framework that embeds a geometry given as a triangle mesh into a block-encoded operator suitable for use in quantum algorithms. 
The framework samples an SDF at Chebyshev nodes from a given mesh, and obtains the polynomial approximation of the SDF, avoiding direct evaluation of the SDF over the entire computational grid. 
Then, applying the Chebyshev recurrence to position operators represented by MPOs yields an MPO representation of the SDF, which is subsequently converted into a block-encoding through local unitary dilation.
We further exploited the gauge freedom of MPOs to reduce the subnormalization factor of the resulting block-encoding. 
By reformulating the gauge optimization problem as an equivalent semidefinite program, we established a framework
for globally optimizing the subnormalization factor within the gauge family considered.
We also developed a matrix-free solver that provides upper and lower bounds on the globally optimal subnormalization factor, allowing us to quantify the optimality gap of the obtained solution.

We theoretically established a sufficient upper bound on the bond dimensions of an MPO that is independent of grid resolution for fixed polynomial degrees and patch decomposition. 
Consequently, both the upper bound of gate counts and the number of ancilla qubits for block-encoding scale only logarithmically with the total number of computational grid points.
Numerical experiments on spherical, toroidal, and cubic geometries showed that the SDF can be represented with moderate bond dimensions and that gauge optimization substantially reduces the subnormalization factor.
Experiments on the detailed \textit{3DBenchy} mesh demonstrated the effectiveness of the multipatch approximation for improving geometric fidelity, illustrating the tradeoff between approximation accuracy and the bond dimension required for their representation.

The proposed framework enables geometry data prepared on a classical computer to be incorporated as callable operators within quantum algorithms. 
Because the zero level set of the SDF identifies the physical boundary, the same representation will be extended to the construction of geometry-dependent PDE coefficients, embedded boundary conditions, and initial distributions. 
More broadly, the MPO-based approach offers a natural extension to the block-encoding of entire discretized PDE operators with spatially varying coefficients by combining
MPO representations of coefficient and differential operators.
This extension would also allow gauge optimization to be performed at the level of the entire PDE operator.
Important directions for future work include rigorous propagation of Chebyshev approximation and compression errors into the block-encoding error, as well as a theoretical characterization of the scaling of the globally optimized subnormalization factor and its relation to the operator norm of the encoded SDF.

\section*{Acknowledgement}
During the preparation of this manuscript, the authors used ChatGPT (GPT-6) to support mathematical proofs, numerical implementations, and manuscript editing. 
The authors reviewed, validated and critically assessed all AI-assisted outputs and take full responsibility for the content of the manuscript.

\appendix
\section{Proof of Theorem~\ref{thm:exact_mpo_bond}}
\label{app:exact_mpo_bond}

We first recall the relation between bond dimensions of MPOs and matrix unfoldings, which follows from the standard rank characterization of tensor-train decompositions~\cite{oseledets2011TensorTrain}.
We specialize this relation to the diagonal operators considered in this work.

Let $Y$ be a diagonal operator on $n$ qubits, defined as
\begin{equation}
    Y = \sum_{s \in \{0,1\}^n}
    y_s | s \rangle \! \langle s|,
\end{equation}
where $s = (s_1, \cdots, s_n)$.
For a cut between sites $k$ and $k+1$, where $1\le k<n$, we express $s=(u, v)$ with $u=(s_1,\ldots,s_k)\in\{0,1\}^k$ and $v=(s_{k+1},\ldots,s_n)\in\{0,1\}^{n-k}$.
The unfolding matrix associated with this cut is defined by
\begin{equation}
    M_k(Y)\in\mathbb{C}^{2^k\times 2^{n-k}},
    \qquad
    [M_k(Y)]_{u,v}:=y_{uv},
    \label{eq:app-unfolding}
\end{equation}
where $uv$ denotes the concatenation of the two binary strings.

The following lemma characterizes the minimum bond dimension of an MPO representing a diagonal operator in terms of the ranks of these unfolding matrices.
We refer to the rank of the unfolding matrix $M_k (Y)$ as the unfolding rank of $Y$ at the cut $k$.
\begin{lem}[Bond dimension and unfolding ranks]
    \label{lem:app-diagonal}
    Let $Y\neq 0$ be a diagonal operator on $n$ qubits, and let $M_k(Y)$ be defined by Eq.~\eqref{eq:app-unfolding}.
    Then the minimum bond dimension for exactly expressing $Y$ as an MPO across cut $k$ is
    \begin{equation}
        \chi_k^{\min}
        =
        \operatorname{rank}M_k(Y),
        \qquad 1\le k<n.
        \label{eq:minimum_bond}
    \end{equation}
    These minimum bond dimensions can be attained simultaneously for every cut.

    Furthermore, canonical rank-only SVD compression with a bond dimension $D$ leaves $Y$ unchanged whenever $\operatorname{rank}M_k(Y)\le D$ for every cut.
    Here, rank-only compression refers to the operation of retaining up to $D$ nonzero singular values in descending order of magnitude.
\end{lem}
\begin{proof}
    We first prove that $\operatorname{rank}M_k(Y)\le\chi_k$ for any MPO representation of $Y$.
    To relate the unfolding to the MPO representation in Eq.~\eqref{eq:mpo-definition}, we consider the diagonal entries of the MPO contraction:
    \begin{equation}
        y_s
        =
        \sum_{\gamma_1,\ldots,\gamma_{n-1}}
        A^{(1)}_{1,\gamma_1,s_1,s_1}
        \cdots
        A^{(n)}_{\gamma_{n-1},1,s_n,s_n}.
        \label{eq:app-mpo-diagonal}
    \end{equation}
    Contracting the first $k$ cores and the remaining $n-k$ cores of the MPO separately, while leaving the bond index $\gamma_k$ open, gives
    \begin{equation}
        [M_k(Y)]_{u,v}
        =
        \sum_{\gamma_k = 1}^{\chi_k}
        V_{u, \gamma_k} W_{\gamma_k, v},
        \label{eq:app-unfolding-factorization}
    \end{equation}
    where $\chi_k$ denotes the bond dimension across the cut between sites $k$ and $k+1$ in a given MPO representation, as defined in Eq.~\eqref{eq:mpo-definition}, and $V_{u, \alpha}$ and $W_{\alpha, v}$ are the left and right interface matrices, i.e.,
    \begin{align}
        V_{u, \alpha}
        &=
        \sum_{\gamma_1,\ldots,\gamma_{k-1}}
        A^{(1)}_{1,\gamma_1,s_1,s_1}
        \cdots
        A^{(k)}_{\gamma_{k-1},\alpha,s_k,s_k}, \\
        W_{\alpha, v}
        &=
        \sum_{\gamma_{k+1},\ldots,\gamma_{n-1}}
        A^{(k+1)}_{\alpha,\gamma_{k+1},s_{k+1},s_{k+1}}
        \cdots
        A^{(n)}_{\gamma_{n-1},1,s_n,s_n}.
    \end{align}
    Thus, $M_k(Y)=VW$, where $V\in\mathbb{C}^{2^k\times\chi_k}$ and $W\in\mathbb{C}^{\chi_k\times 2^{n-k}}$.
    It follows that
    \begin{equation}
        \operatorname{rank}M_k(Y)\le\chi_k.
        \label{eq:app-rank-lower-bound}
    \end{equation}
    On the other hand, by Ref.~\cite[Theorem~2.1]{oseledets2011TensorTrain}, the tensor of diagonal entries
    $y_{s_1,\ldots,s_n}$ admits an exact tensor-train decomposition (herein, matrix product state; MPS)
    with bond dimensions at most
    $r_k := \operatorname{rank} M_k(Y)$ at every cut $k$.
    This decomposition directly yields an MPO representation
    of $Y$ with the same bond dimensions by assigning the core tensors of the MPS to the diagonal physical entries of the MPO and setting all off-diagonal entries to zero.
    Together with Eq.~\eqref{eq:app-rank-lower-bound}, this proves Eq.~\eqref{eq:minimum_bond} and shows that the minimum bond dimensions are attained simultaneously at every cut.

    Finally, consider canonical rank-only SVD compression with a bond dimension $D$, assuming that $\operatorname{rank} M_k(Y) \leq D$ for every cut $k$.
    We consider a left-to-right compression sweep after converting the MPO into right-canonical form without truncation.
    Suppose that all preceding compressions have been exact.
    Let $Q_{\leq k-1}$ denote the left-interface matrix
    obtained by contracting the first $k-1$ cores, with
    $Q_{\leq 0}=1$.
    Similarly, let $Q_{\geq k+1}$ denote the right-interface matrix obtained by contracting the remaining $n-k$ cores.
    Since the preceding cores are left-orthonormal and the remaining cores are right-orthonormal, we have
    \begin{align}
        Q_{\leq k-1}^{\dagger}Q_{\leq k-1} &= I, \\
        Q_{\geq k+1}Q_{\geq k+1}^{\dagger} &= I.
    \end{align}
    Let $C_k$ denote the matrix obtained by reshaping the
    $k$-th core, to which the SVD is applied.
    The unfolding matrix at cut $k$ can then be expressed as
    \begin{align}
        M_k(Y)
        = (Q_{\leq k-1}\otimes I_2) C_k Q_{\geq k+1}.
    \end{align}
    Since the left and right interface matrices are isometric, $C_k$ and $M_k(Y)$ have the same nonzero singular values. 
    Consequently,
    \begin{align}
        \operatorname{rank} C_k
        = \operatorname{rank} M_k(Y)
        \leq D.
    \end{align}
    Thus, the SVD at cut $k$ retains all nonzero singular
    values and introduces no truncation error.
    By induction, the entire left-to-right sweep leaves
    $Y$ unchanged. 
\end{proof}

Using this characterization, we next derive explicit bounds on the unfolding ranks of of a diagonal operator obtained by polynomial transformation of the position operator restricted to rectangular patches $B^{(p)}$.
\begin{lem}[Unfolding rank bounds for polynomial operators on rectangular patches]
    \label{lem:app-supported-polynomial}
    Let $\widetilde{\Phi}^{(p)}$ denote the $p$-th summand in Eq.~ \eqref{eq:diagonal-mpo}, so that $\widetilde{\Phi}=\sum_p\widetilde{\Phi}^{(p)}$.
    Let the Chebyshev degrees in this patch be $d_1^{(p)},d_2^{(p)},d_3^{(p)}$, and define $q_\mu^{(p)}:=d_\mu^{(p)}+1$ for $\mu\in\{1,2,3\}$.
    
    Under the qubit ordering specified in Sec.~\ref{sec:MPO}, the unfolding ranks of $\widetilde{\Phi}^{(p)}$ across cuts within the $x$, $y$, and $z$ registers satisfy
    \begin{align}
        \operatorname{rank}M_k(\widetilde{\Phi}^{(p)})
        &\le q_1^{(p)}+2
        && \text{($x$-register cuts)}, \nonumber\\
        \operatorname{rank}M_k(\widetilde{\Phi}^{(p)})
        &\le q_2^{(p)}
        \min\{q_1^{(p)},q_3^{(p)}\}
        +2\min\{q_1^{(p)},
        q_2^{(p)}q_3^{(p)}\}
        && \text{($y$-register cuts)}, \\
        \operatorname{rank}M_k(\widetilde{\Phi}^{(p)})
        &\le q_3^{(p)}
        +2\min\{q_1^{(p)}q_2^{(p)},
        q_3^{(p)}\}
        && \text{($z$-register cuts)}. \nonumber
    \end{align}
    At the cuts between the $x$ and $y$ registers and between the $y$ and $z$ registers, the unfolding ranks are bounded by $\min\{q_1^{(p)},q_2^{(p)}q_3^{(p)}\}$ and $\min\{q_1^{(p)}q_2^{(p)},q_3^{(p)}\}$, respectively.
    These bounds hold for arbitrary choices of the Chebyshev coefficients within the specified degree ranges, and hence also for any partial sum of the Chebyshev expansion defining $\widetilde{\Phi}^{(p)}$.
\end{lem}
\begin{proof}
    Throughout the proof, we fix a patch $p$ and suppress the superscript $(p)$ for readability.
    For $\mu\in\{1,2,3\}$, let $\xi_\mu(m_\mu)$ and $\pi_\mu(m_\mu)$ denote the diagonal entries of $\Xi_\mu^{(p)}$ and $\Pi_\mu^{(p)}$, respectively, where $m_\mu\in\{0,\ldots,2^{n_\mu}-1\}$.
    By the definitions of the uniform grid and the normalized coordinate operator,
    \begin{equation}
        \xi_\mu(m_\mu)
        =\alpha_\mu+\beta_\mu m_\mu,
        \label{eq:app-affine-grid}
    \end{equation}
    where $\alpha_\mu$ and $\beta_\mu$ are constants.
    Moreover, $\pi_\mu(m_\mu)\in\{0,1\}$, and its support is a contiguous interval of grid indices.
    
    Since the Chebyshev polynomials of degrees $0,\ldots,d_\mu$ span the polynomials of degree at most $d_\mu$, the diagonal entries of $\widetilde{\Phi}^{(p)}$ can be written as
    \begin{align}
        y_{m_1,m_2,m_3}
        &=
        \pi_1(m_1)\pi_2(m_2)\pi_3(m_3)
        \sum_{j=0}^{d_1}
        \sum_{k=0}^{d_2}
        \sum_{\ell=0}^{d_3}
        a_{jk\ell}
        \xi_1(m_1)^j
        \xi_2(m_2)^k
        \xi_3(m_3)^\ell,
        \label{eq:app-polynomial-values}
    \end{align}
    for suitable coefficients $a_{jk\ell}\in\mathbb C$.

    \emph{Prefix--suffix decomposition.}
    Consider a cut after the first $t$ bits of the $\mu$ register, where $1\le t<n_\mu$.
    Since the bits are ordered from most to least significant, the integer index $m_\mu$ can be decomposed as
    \begin{equation}
        m_\mu=Su+v,
        \qquad
        S=2^{n_\mu-t},
        \label{eq:app-index-split}
    \end{equation}
    where $u\in\{0,\ldots,2^t-1\}$ and $v\in\{0,\ldots,S-1\}$ are the prefix and suffix indices, respectively.
    For each fixed $u$, the indices $Su,\ldots,Su+S-1$ form a block of $S$ consecutive grid points.
    Equation~\eqref{eq:app-affine-grid} gives
    \begin{equation}
        \xi_\mu(Su+v)
        =
        \xi_\mu(Su)+\beta_\mu v.
        \label{eq:app-coordinate-split}
    \end{equation}
    
    Since the support of $\pi_\mu$ is a consecutive range of grid indices,
    each block is either fully inside, fully outside, or
    partially inside the support.
    Only the blocks containing the two endpoints of the
    support can be partially included.
    Consequently,
    \begin{equation}
        \pi_\mu(Su+v)
        =
        \mathbbm{1}_{\mathcal{F}}(u)
        +
        \sum_{e\in\mathcal{E}}
        \mathbbm{1}_{\{e\}}(u)
        \pi_\mu(Se+v),
        \qquad |\mathcal{E}|\le2,
        \label{eq:app-interval-split}
    \end{equation}
    where $\mathcal{F}$ and $\mathcal{E}$ denote the sets of prefix indices corresponding to fully included and partially included blocks, respectively, and $\mathbbm{1}_\mathcal{A}(u)$ is the indicator function of a set $\mathcal{A}$, equal to one if $u \in \mathcal{A}$ and zero otherwise.
    By the subadditivity of matrix rank, it suffices to bound the contributions from these blocks separately.

    \emph{$x$-register cuts.}
    For a cut within the $x$ register, the row index of the unfolding matrix is $u$, while the column indices are $(v,m_2,m_3)$.
    We first consider the unfolding matrix $M^{\mathrm{full}}$ formed by the contributions from fully included blocks.
    Its entries are given by
    \begin{equation}
        M^{\mathrm{full}}_{u,(v,m_2,m_3)}
        =
        \mathbf1_{\mathcal F}(u)
        \pi_2(m_2)\pi_3(m_3)
        \sum_{j=0}^{d_1}
        \sum_{k=0}^{d_2}
        \sum_{\ell=0}^{d_3}
        a_{jk\ell}
        \xi_1(Su+v)^j
        \xi_2(m_2)^k
        \xi_3(m_3)^\ell.
        \label{eq:app-x-cut-unfolding-matrix}
    \end{equation}
    Using Eq.~\eqref{eq:app-coordinate-split}, the binomial theorem gives
    \begin{equation}
        \xi_1(Su+v)^j
        =
        \sum_{h=0}^{j}
        \binom{j}{h}
        \xi_1(Su)^h
        (\beta_1 v)^{j-h}.
        \label{eq:app-x-binomial}
    \end{equation}
    Substituting this expansion into Eq.~\eqref{eq:app-x-cut-unfolding-matrix} and swapping the order of summations, we obtain
    \begin{align}
        M^{\mathrm{full}}_{u,(v,m_2,m_3)}
        &=
        \sum_{h=0}^{d_1}
        \underbrace{
        \mathbbm{1}_{\mathcal F}(u)\xi_1(Su)^h
        }_{V_h(u)}
        \times
        \underbrace{
        \pi_2(m_2)\pi_3(m_3)
        \sum_{j=h}^{d_1}
        \sum_{k=0}^{d_2}
        \sum_{\ell=0}^{d_3}
        a_{jk\ell}\binom{j}{h}
        (\beta_1v)^{j-h}
        \xi_2(m_2)^k
        \xi_3(m_3)^\ell
        }_{W_h(v,m_2,m_3)} \nonumber \\
        &=
        \sum_{h=0}^{d_1} V_h(u) W_h(v,m_2,m_3).
    \end{align}
    Since 
    \begin{equation}
        M^{\mathrm{full}}
        =
        \sum_{h=0}^{d_1} V_h W_h^{\mathsf T}, 
    \end{equation}
    the subadditivity of matrix rank gives
    \begin{equation}
        \operatorname{rank}M^{\mathrm{full}}
        \le d_1+1=q_1.
    \end{equation}

    Next, consider the contribution from a boundary block $e\in\mathcal E$.
    By Eq.~\eqref{eq:app-interval-split}, its unfolding matrix is given by
    \begin{equation}
        M^{(e)}_{u,(v,m_2,m_3)}
        =
        \mathbbm{1}_{\{e\}}(u)
        \pi_1(Se+v)
        \pi_2(m_2)\pi_3(m_3)
        \sum_{j=0}^{d_1}
        \sum_{k=0}^{d_2}
        \sum_{\ell=0}^{d_3}
        a_{jk\ell}
        \xi_1(Se+v)^j
        \xi_2(m_2)^k
        \xi_3(m_3)^\ell.
    \end{equation}
    Since $\mathbbm{1}_{\{e\}}(u)$ vanishes unless $u=e$, the matrix $M^{(e)}$ has at most one nonzero row. Hence,
    \begin{equation}
        \operatorname{rank}M^{(e)}\le 1.
    \end{equation}
    Finally, using
    \begin{equation}
        M_k(\widetilde{\Phi}^{(p)})
        =
        M^{\mathrm{full}}
        +
        \sum_{e\in\mathcal E}M^{(e)},
    \end{equation}
    the subadditivity of matrix rank and $|\mathcal E|\le 2$ yield
    \begin{equation}
        \operatorname{rank}
        M_k(\widetilde{\Phi}^{(p)})
        \le
        \operatorname{rank}M^{\mathrm{full}}
        +
        \sum_{e\in\mathcal E}
        \operatorname{rank}M^{(e)}
        \le q_1+|\mathcal E|
        \le q_1+2.
    \end{equation}
    This proves the bound for cuts within the $x$ register.

    \emph{$y$-register cuts.}
    For cuts within the $y$ register, the row and column indices are $(m_1,u)$ and $(v,m_3)$, respectively.
    Applying the binomial expansion
    \begin{equation}
        \xi_2(Su+v)^k
        =
        \sum_{h=0}^{k}
        \binom{k}{h}
        \xi_2(Su)^h
        (\beta_2 v)^{k-h},
    \end{equation}
    the full-block contribution can be expressed as a sum of at most $q_1q_2$ outer products by grouping terms according to the row dependence $\xi_1(m_1)^j \xi_2(Su)^h$, where $0\le j\le d_1$ and $0 \le h \le d_2$.
    Alternatively, grouping terms according to the column dependence $(\beta_2 v)^h \xi_3(m_3)^\ell$ gives at most $q_2q_3$ outer products.
    Therefore,
    \begin{equation}
        \operatorname{rank}M^{\mathrm{full}}
        \le \min\{q_1q_2,q_2q_3\}
        =q_2\min\{q_1,q_3\}.
    \end{equation}

    For a boundary block $e\in\mathcal E$, the prefix index is fixed to $u=e$.
    Thus, the row dependence involves only the powers $\xi_1(m_1)^j$, while the column dependence involves the powers $(\beta_2 v)^h \xi_3(m_3)^\ell$.
    Consequently,
    \begin{equation}
        \operatorname{rank}M^{(e)}
        \le \min\{q_1,q_2q_3\}.
    \end{equation}
    Using $|\mathcal E|\le2$ and rank subadditivity, we obtain
    \begin{equation}
        \operatorname{rank}M_k(\widetilde{\Phi}^{(p)})
        \le q_2\min\{q_1,q_3\}
        +2\min\{q_1,q_2q_3\}.
    \end{equation}

    \emph{$z$-register cuts.}
    The row indices are $(m_1,m_2,u)$, and the column index is $v$.
    Expanding $\xi_3(Su+v)^\ell$ by the binomial theorem and grouping the terms according to $(\beta_3 v)^h$ gives
    \begin{equation}
        \operatorname{rank}M^{\mathrm{full}}
        \le q_3.
    \end{equation}
    For a boundary block $e\in\mathcal E$, the prefix index is fixed.
    The row dependence is spanned by the $q_1q_2$ products $\xi_1(m_1)^j \xi_2(m_2)^k$, while the column dependence is spanned by the $q_3$ powers $(\beta_3 v)^h$.
    Hence,
    \begin{equation}
        \operatorname{rank}M^{(e)}
        \le\min\{q_1q_2,q_3\}.
    \end{equation}
    It follows that
    \begin{equation}
        \operatorname{rank}M_k(\widetilde{\Phi}^{(p)})
        \le q_3+2\min\{q_1q_2,q_3\}.
    \end{equation}

    \emph{Cuts between registers.}
    At the cut between the $x$ and $y$ registers, the row and column indices of the unfolding matrix are $m_1$ and $(m_2,m_3)$, respectively.
    By Eq.~\eqref{eq:app-polynomial-values}, the unfolding matrix can be expressed as a sum of at most $q_1$ outer products by grouping terms according to $\xi_1(m_1)^j$.
    Alternatively, grouping terms according to $\xi_2(m_2)^k \xi_3(m_3)^\ell$ gives at most $q_2q_3$ outer products.
    Hence,
    \begin{equation}
        \operatorname{rank}M_{n_1}
        (\widetilde{\Phi}^{(p)})
        \le\min\{q_1,q_2q_3\}.
    \end{equation}
    Similarly, at the cut between the $y$ and $z$ registers, the row and column dependencies are spanned by at most $q_1q_2$ and $q_3$ functions, respectively, giving
    \begin{equation}
        \operatorname{rank}M_{n_1+n_2}
        (\widetilde{\Phi}^{(p)})
        \le\min\{q_1q_2,q_3\}.
    \end{equation}

    \vspace{3mm}
    Finally, all the above bounds depend only on the polynomial degrees and the rectangular support, not on the coefficients $a_{jk\ell}$.
    Hence they remain valid for arbitrary choices of the Chebyshev coefficients and for any partial sum of the expansion.
\end{proof}

Lemma~\ref{lem:app-supported-polynomial} provides rank bounds that hold uniformly over all coefficients within the specified degree ranges.
Together with Lemma~\ref{lem:app-diagonal}, these bounds will establish not only exact representability of the final operator but also exactness of each compression in its construction.
\begin{proof}[Proof of Theorem~\ref{thm:exact_mpo_bond}]
    We prove the statement in three steps.
    First, we derive upper bounds on the bond dimensions required to represent the finite Chebyshev expansion and all its partial sums exactly as an MPO.
    Second, we show that the MPO compressions following the multiplication and subsequent subtraction in each Chebyshev recurrence step are exact. 
    Finally, we apply the same rank bound to every compressed addition in the MPO assembly in Eq.~\eqref{eq:mpo-cheb-sdf}.

    \emph{Step 1: Rank bounds for the Chebyshev expansion and its partial sums.}
    To guarantee exact compression after each MPO addition, we need to bound the unfolding ranks of not only the final operator but also every intermediate partial sum.
    Consider an arbitrary partial sum $\Psi$ of the expansion in Eq.~\eqref{eq:mpo-cheb-sdf}, and denote its contribution from patch $p$ by $\Psi^{(p)}$, so that $\Psi=\sum_{p=1}^{P}\Psi^{(p)}$.
    Since taking a partial sum only sets some Chebyshev coefficients to zero, $\Psi^{(p)}$ is a polynomial of separate degrees at most $(d_1^{(p)},d_2^{(p)},d_3^{(p)})$ in the normalized position operators, multiplied by the same rectangular patch projector $\Pi_1^{(p)}\otimes\Pi_2^{(p)}\otimes\Pi_3^{(p)}$ as in Eq.~\eqref{eq:diagonal-mpo}. 
    Lemma~\ref{lem:app-supported-polynomial} therefore gives, for every cut $k$ within a coordinate register,
    \begin{equation}
        \operatorname{rank}M_k(\Psi^{(p)})\le
        \begin{cases}
        R_1^{(p)}, & k\text{ in the }x\text{ register},\\
        R_2^{(p)}, & k\text{ in the }y\text{ register},\\
        R_3^{(p)}, & k\text{ in the }z\text{ register}.
        \end{cases}
    \end{equation}
    For the cuts between the coordinate registers, the same lemma yields
    \begin{align}
        \operatorname{rank}M_{n_1}(\Psi^{(p)})
        &\le \min\{q_1^{(p)},q_2^{(p)}q_3^{(p)}\}
        \le q_1^{(p)}\le R_1^{(p)},\\
        \operatorname{rank}M_{n_1+n_2}(\Psi^{(p)})
        &\le \min\{q_1^{(p)}q_2^{(p)},q_3^{(p)}\}
        \le q_3^{(p)}\le R_3^{(p)}.
    \end{align}
    Since unfolding is linear, the subadditivity of matrix ranks gives, at every cut,
    \begin{align}
        \operatorname{rank}M_k(\Psi)
        &=\operatorname{rank}\!\left(\sum_{p=1}^{P}M_k(\Psi^{(p)})\right)
        \le \sum_{p=1}^{P}\operatorname{rank}M_k(\Psi^{(p)}) \nonumber \\
        &\le
        \max\left\{
        \sum_{p=1}^{P}R_1^{(p)},
        \sum_{p=1}^{P}R_2^{(p)},
        \sum_{p=1}^{P}R_3^{(p)}
        \right\}
        =D_{\mathrm{suff}}.
        \label{eq:app-partial-sum-bound}
    \end{align}
    In particular, this holds for the complete sum $\Psi=\widetilde{\Phi}$.
    Lemma~\ref{lem:app-diagonal} then ensures that every such partial sum admits an exact MPO representation with bond dimensions at most $D_{\mathrm{suff}}$, and that canonical rank-only compression with $D\ge D_{\mathrm{suff}}$ leaves each partial sum unchanged.

    \emph{Step 2: Exactness of the Chebyshev recurrences.}
    Fix a patch $p$ and one coordinate direction $\mu\in\{1,2,3\}$.
    The one-register argument in the proof of Lemma~\ref{lem:app-supported-polynomial} implies that, for any polynomial $f$ of degree at most $j$, the supported diagonal operator $f(\Xi_\mu^{(p)})\Pi_\mu^{(p)}$ satisfies
    \begin{equation}
        \operatorname{rank}M_k\!\left(
         f(\Xi_\mu^{(p)})\Pi_\mu^{(p)}\right)
        \le (j+1)+2=j+3,
        \label{eq:app-univariate-supported-bound}
    \end{equation}
    at every cut of this register.
    Moreover, by definition in Eqs.~\eqref{eq:R1}--\eqref{eq:exact_mpo_bond_bound} and the assumption $D\geq D_{\mathrm{suff}}$, we have
    \begin{equation}
        R_\mu^{(p)}\ge q_\mu^{(p)}+2=d_\mu^{(p)}+3,
        \qquad
        D\ge D_{\mathrm{suff}}\ge R_\mu^{(p)}.
        \label{eq:app-recurrence-cap}
    \end{equation}
    For the initial operators $\widehat{T}_{\mu, 0}^{(p)}=\Pi_\mu^{(p)}$ and $\widehat{T}_{\mu, 1}^{(p)}=\Xi_\mu^{(p)}\Pi_\mu^{(p)}$ in Eq.~\eqref{eq:operator-cheb-x}, the degree-zero basis $\widehat{T}_{\mu,0}^{(p)}$ is always required, while the degree-one basis $\widehat{T}_{\mu,1}^{(p)}$ is constructed only when $d_\mu^{(p)}\ge1$.
    By Eq.~\eqref{eq:app-univariate-supported-bound}, their required bond dimensions are at most $3$ and $4$, respectively, both within the bound $D$ of Eq.~\eqref{eq:app-recurrence-cap} whenever the corresponding basis is needed.
    If $d_\mu^{(p)}\le1$, no further recurrence step is required.
    
    Suppose now that $2\le j\le d_\mu^{(p)}$ and that all preceding recurrence steps have been exact, i.e.,
    \begin{equation}
        \widehat{T}_{\mu, j-1}^{(p)}
        =T_{j-1}(\Xi_\mu^{(p)})\Pi_\mu^{(p)},
        \qquad
        \widehat{T}_{\mu,j-2}^{(p)}
        =T_{j-2}(\Xi_\mu^{(p)})\Pi_\mu^{(p)}.
    \end{equation}
    Since $\Xi_\mu^{(p)}$ and $\Pi_\mu^{(p)}$ commute and $(\Pi_\mu^{(p)})^2=\Pi_\mu^{(p)}$, the input of the compression following the multiplication in Eq.~\eqref{eq:operator-cheb-x} is
    \begin{align}
        (\Xi_\mu^{(p)}\Pi_\mu^{(p)})
        \widehat{T}_{\mu, j-1}^{(p)}
        &=\Xi_\mu^{(p)}\Pi_\mu^{(p)}
         T_{j-1}(\Xi_\mu^{(p)})\Pi_\mu^{(p)} \nonumber \\
        &=\Xi_\mu^{(p)}T_{j-1}(\Xi_\mu^{(p)})
        \Pi_\mu^{(p)}.
    \end{align}
    This is a supported polynomial of degree at most $j$.
    Hence Eqs.~\eqref{eq:app-univariate-supported-bound} and \eqref{eq:app-recurrence-cap} imply
    \begin{equation}
        \operatorname{rank}M_k\!\left(
        \Xi_\mu^{(p)}\Pi_\mu^{(p)}
        \widehat{T}_{\mu, j-1}^{(p)}\right)
        \le j+3\le d_\mu^{(p)}+3\le D,
    \end{equation}
    for every cut.
    By Lemma~\ref{lem:app-diagonal}, the compression after this multiplication is exact.
    The subsequent subtraction therefore has the exact input
    \begin{align}
        2\Xi_\mu^{(p)}\Pi_\mu^{(p)}
        \widehat{T}_{\mu, j-1}^{(p)}
        -\widehat{T}_{\mu, j-2}^{(p)}
        &=\left[
        2\Xi_\mu^{(p)}T_{j-1}(\Xi_\mu^{(p)})
        -T_{j-2}(\Xi_\mu^{(p)})\right]\Pi_\mu^{(p)} \nonumber \\
        &=T_j(\Xi_\mu^{(p)})\Pi_\mu^{(p)},
    \end{align}
    where the last equality is the Chebyshev recurrence.
    This operator is again a supported polynomial of degree at most $j$. Thus, its unfolding ranks are at most $j+3\le D$, and Lemma~\ref{lem:app-diagonal} makes the compression after the subtraction exact as well. 
    We conclude by induction that
    \begin{equation}
        \widehat{T}_{\mu, j}^{(p)}
        =T_j(\Xi_\mu^{(p)})\Pi_\mu^{(p)},
        \qquad 0\le j\le d_\mu^{(p)},
    \end{equation}
    with no error introduced by any recurrence compression.

    \emph{Step 3: Exactness of sequential MPO assembly.}
    By Step 2, every Chebyshev basis operator in Eq.~\eqref{eq:mpo-cheb-sdf} is constructed exactly.
    Consequently, each term
    \begin{equation}
        c_{jkl}^{(p)}
        \widehat{T}_{1, j}^{(p)}\otimes
        \widehat{T}_{2, k}^{(p)}\otimes
        \widehat{T}_{3, l}^{(p)},
    \end{equation}
    is exact.
    No additional truncation is needed to form this tensor product.

    Now, let $O_1,\ldots,O_L$ denote the terms in Eq.~\eqref{eq:mpo-cheb-sdf} in the order in which they are assembled.
    Their partial sums are defined by
    \begin{equation}
        \Psi_0=0,\qquad
        \Psi_t=\sum_{j=1}^{t} O_j
        \quad (1\le t\le L).
    \end{equation}
    Step~1 guarantees that
    \begin{align}
        \operatorname{rank}M_k(\Psi_t)
        \leq D_{\mathrm{suff}}\leq D,
        \label{eq:app-assembly-rank}
    \end{align}
    for every cut $k$ and every $t$.
    Thus, by Lemma~\ref{lem:app-diagonal}, compression to bond dimension $D$ leaves every $\Psi_t$ unchanged.    
    
    We now prove by induction on $t$ that each compressed
    MPO addition produces the exact partial sum $\Psi_t$.
    The claim holds for $t=0$, since $\Psi_0=0$.
    Suppose that the MPO obtained after the $(t-1)$-th addition represents $\Psi_{t-1}$ exactly.
    Since $O_t$ is also constructed exactly, the operator before the next compression is
    \begin{equation}
        \Psi_{t-1} + O_t
        =\sum_{j=1}^{t-1} O_j + O_t
        =\sum_{j=1}^{t} O_j
        = \Psi_t.
    \end{equation}
    By Eq.~\eqref{eq:app-assembly-rank}, this operator has unfolding ranks at most $D$ at every cut.
    Therefore, Lemma~\ref{lem:app-diagonal} guarantees that compression to bond dimension $D$ leaves $\Psi_t$ unchanged.
    Hence the MPO obtained after the $t$-th addition represents $\Psi_t$ exactly, completing the induction.
    In particular, after all $L$ terms have been assembled, the resulting MPO represents
    \begin{equation}
        \Psi_L = \sum_{j=1}^{L} O_j = \widetilde{\Phi},
    \end{equation}
    exactly.
    This proves the sufficient bond dimension for exact MPO construction for Eq.~\eqref{eq:mpo-cheb-sdf}.

    \vspace{3mm}
    The low-rank construction in Eq.~\eqref{eq:mpo-approx-sdf} obeys the same argument.
    Indeed, each factor $F_{1,a}^{(p)},F_{2,b}^{(p)},F_{3,c}^{(p)}$ in Eq.~\eqref{eq:separated-polynomials} is a univariate polynomial of degree at most $d_1^{(p)},d_2^{(p)},d_3^{(p)}$, respectively, in the corresponding patch.
    All intermediate sums used to form these factors satisfy the one-register bound in Eq.~\eqref{eq:app-univariate-supported-bound}, while every partial sum in the final assembly satisfies Eq.~\eqref{eq:app-partial-sum-bound}.
    Thus all rank-only compressions are exact.

    Finally, if $d_1^{(p)}=d_2^{(p)}=d_3^{(p)}=d$ for all $p$, then $q_1^{(p)}=q_2^{(p)}=q_3^{(p)}=d+1$, and
    \begin{equation}
        D_{\mathrm{suff}}=P(d+1)(d+3),
    \end{equation}
    which proves Eq.~\eqref{eq:exact_mpo_bond_isotropic}. 
\end{proof}

\section{Proof of Theorem~\ref{thm:gauge_optimization_optimality}}
\label{app:gauge_optimality}

Let $H_0^\star$ denote the infimum of the objective in Eq.~\eqref{eq:chain-gauge-sdp}. 
The construction in Eq.~\eqref{eq:gauge-to-metric} gives feasible solutions with $H_0=\alpha(G)^2$ for any admissible gauges. 
Hence,
\begin{equation}
    H_0^\star \leq (\alpha^\star)^2.
    \label{eq:gauge-sdp-lower}
\end{equation}

Conversely, we consider any feasible $\{H_k\}$ and construct positive-definite and feasible solutions by convex combination, as follows:
\begin{align}
    H_k^{(\varepsilon)}&=(1-\varepsilon)H_k+\varepsilon H_k^{(0)},
   \qquad 0<\varepsilon<1,
\end{align}
where, $H_k^{(0)}$ is defined as
\begin{equation}
    H_k^{(0)} :=
    \left(\prod_{j=k+1}^{n}(\beta_j (\{I_{\chi_k}\}))^2\right)I_{\chi_k},
    \qquad k=0,\ldots,n.
    \label{eq:gauge-identity-metrics}
\end{equation}
These matrices are trivial solutions obtained by substituting the identity gauges $G_k=I_{\chi_k}$ into Eq.~\eqref{eq:gauge-to-metric}, and are positive definite and feasible by construction.
Therefore, matrices $H_k^{(\varepsilon)}$ are also positive definite and feasible solution, and thus, we can recover invertible gauges by
\begin{equation}
    G_k^{(\varepsilon)}
    =(H_k^{(\varepsilon)})^{1/2},
    \qquad k=1,\ldots,n.
\end{equation}
For $k=2,\ldots,n$, the affine constraints yield
\begin{equation}
    (H_{k-1}^{(\varepsilon)})^{-1/2}\Lambda^{(k,b)} H_k^{(\varepsilon)}
    \left(\Lambda^{(k,b)}\right)^\top (H_{k-1}^{(\varepsilon)})^{-1/2}
    \preceq I_{\chi_{k-1}},
\end{equation}
which implies
\begin{equation}
    \|(G_{k-1}^{(\varepsilon)})^{-1}\Lambda^{(k,b)} G_k^{(\varepsilon)} \| \leq 1.
\end{equation}
For $k=1$, the affine constraint gives
\begin{equation}
    \|\Lambda^{(1,b)} G_1^{(\varepsilon)} \| \leq \sqrt{H_0^{(\varepsilon)}}.
\end{equation}
Thus, $\beta_1(G^{(\varepsilon)}) \leq \sqrt{H_0^{(\varepsilon)}}$ and $\beta_k(G^{(\varepsilon)}) \leq 1$ for $k \geq 2$, which implies $\alpha(G^{(\varepsilon)}) \leq \sqrt{H_0^{(\varepsilon)}}$.
By the definition of $\alpha^\star$, we therefore have
\begin{equation}
    (\alpha^\star)^2
    \leq\alpha(G^{(\varepsilon)})^2
    \leq H_0^{(\varepsilon)}.
\end{equation}
Taking the limit $\varepsilon\to0^+$ gives $(\alpha^\star)^2 \leq H_0$.
Since this inequality holds for every feasible solution, taking the infimum over all feasible solutions gives
\begin{equation}
    (\alpha^\star)^2 \leq H_0^\star.
    \label{eq:gauge-sdp-upper}
\end{equation}
If an optimal solution of SDP satisfies $H_k^\star\succ0$ for all $k$, the gauges $G_k^\star=(H_k^\star)^{1/2}$ can be recovered directly without taking the convex combination.
Combining Eqs.~\eqref{eq:gauge-sdp-lower} and \eqref{eq:gauge-sdp-upper},
we obtain
\begin{equation}
    \alpha^\star=\sqrt{H_0^\star}.
\end{equation}
This equivalence establishes a global convex formulation for gauge optimization.

\section{Matrix-free solution of the gauge optimization SDP}
\label{app:matrix-free-gauge-sdp}

Here, we describe the matrix-free implementation of the gauge optimization in Sec.~\ref{sec:gauge_optimization}.

\subsection{Matrix-free PDHG}

We describe a matrix-free implementation of the primal--dual hybrid gradient (PDHG) method~\cite{chambolle2011first} for solving the SDP in Eq.~\eqref{eq:chain-gauge-sdp}.
We focus on MPOs whose local tensors are diagonal in the physical indices, as considered in this work.

For numerical stability, we rescale the local blocks as
\begin{equation}
    \widehat{\Lambda}^{(k,b)}
    =\frac{\Lambda^{(k,b)}}{\beta_k},
    \qquad
    \beta_k=\max_b\|\Lambda^{(k,b)}\|,
\end{equation}
so that $\|\widehat{\Lambda}^{(k,b)}\|\leq1$.
Let $\alpha_{\mathrm{ref}}=\prod_{k=1}^n\beta_k$ denote the subnormalization factor of the reference MPO before optimization.
By Theorem~\ref{thm:gauge_optimization_optimality}, the infimum $H_{0, \mathrm{res}}^\star$ of the objective function of the rescaled SDP satisfies $\alpha^\star=\alpha_{\mathrm{ref}} \sqrt{H_{0, \mathrm{res}}^\star}$ where the prefactor $\alpha_{\mathrm{ref}}$ appears due to rescaling.

Let $H=(H_0,H_1,\ldots,H_{n-1})$ denote the optimization variables of the rescaled SDP, with $H_n=1$.
We define the affine constraint operator $J(H)$ whose $(k,b)$ component is given as
\begin{equation}
    J_{k,b}(H)
    =
    \widehat{\Lambda}^{(k,b)}H_k
    \bigl(\widehat{\Lambda}^{(k,b)}\bigr)^\top
    -H_{k-1},
    \qquad b\in\{0,1\},\quad k=1,\ldots,n,
    \label{eq:mf-constraint-action}
\end{equation}
where the SDP constraints are $J_{k,b}(H) \preceq 0$.
We decompose the affine operator as
\begin{equation}
    J(H) = \mathcal{A}(H) + B,
\end{equation}
where $\mathcal{A}$ is its linear part and $B$ is the constant part arising from the boundary condition $H_n=1$.

Since the chain inequalities $J_{k,b}(H) \preceq 0$ imply $H_k \succeq 0$ and $H_0 \geq 0$ by backward induction from $H_n=1$, the explicit positivity constraints can be omitted.
Introducing positive-semidefinite dual variables $Z=\{Z_{k,b}\}_{k,b}$, where $Z_{k,b}\in\mathbb{R}^{\chi_{k-1}\times\chi_{k-1}}$, we express the SDP as the saddle-point problem
\begin{equation}
    \min_{H \in \mathcal{H}}
    \max_{Z \in \mathcal{Z}_+}
    \left\{
        \langle e_0, H \rangle
        +\langle Z, \mathcal{A}(H) + B \rangle
    \right\},
    \label{eq:gauge-saddle-point}
\end{equation}
where $\langle e_0, H \rangle = H_0$, $\mathcal{H}$ is the admissible space of $H_k$, and $\mathcal{Z}_+$ is the space of the positive-semidefinite cones for the dual variables.
The inner products are defined as the sums of the Frobenius inner products over the corresponding blocks.

PDHG solves this saddle-point problem by alternating
primal and dual updates~\cite{chambolle2011first}:
\begin{equation}
\begin{aligned}
    Z^{j+1}
    &=
    \Pi_{\mathcal{Z}_+}
    \bigl( Z^j + \sigma (\mathcal{A} (\overline{H}^j) + B ) \bigr),\\
    H^{j+1}
    &=
    \Pi_{\mathcal{H}}
    \bigl( H^j - \tau (\mathcal{A}^* (Z^{j+1}) + e_0 ) \bigr),\\
    \overline{H}^{j+1}
    &=2H^{j+1} - H^j,
\end{aligned}
\label{eq:gauge-pdhg}
\end{equation}
where $\mathcal{A}^*$ is the adjoint of $\mathcal{A}$, $\tau$ and $\sigma$ are the primal and dual step sizes, respectively, and $\Pi$ denotes projection.
The projection onto $\mathcal{Z}_+$ is performed by replacing the negative eigenvalues of each dual matrix with zero.
During updates, PDHG requires only the actions of $\mathcal{A}$ and $\mathcal{A}^*$.
We exploit this property to avoid assembling the SDP coefficient matrix.
The action of $\mathcal{A}$ is directly evaluated through the local matrix products in Eq.~\eqref{eq:mf-constraint-action}.
To evaluate the adjoint action $\mathcal{A}^*$, we introduce
\begin{align}
    Y_k(Z)
    &:=
    \sum_{b=0}^1 Z_{k,b},\\
    W_k(Z)
    &:=
    \sum_{b=0}^1
    \bigl(\widehat{\Lambda}^{(k,b)}\bigr)^\top
    Z_{k,b}
    \widehat{\Lambda}^{(k,b)}.
    \label{eq:mf-dual-chain}
\end{align}
Using the cyclic property of the trace, we obtain
\begin{align}
    \langle \mathcal{A}(H), Z \rangle
    &=
    \sum_{k=1}^{n-1}\operatorname{tr}
    \bigl( H_k W_k(Z) \bigr)
    -
    \sum_{k=1}^{n}\operatorname{tr}
    \bigl(H_{k-1} Y_k(Z) \bigr)
    \nonumber\\
    &=
    -H_0 \operatorname{tr}Y_1(Z)
    +
    \sum_{k=1}^{n-1}
    \operatorname{tr}
    \left(
        H_k \bigl( W_k(Z) - Y_{k+1}(Z)\bigr)
    \right).
\end{align}
Hence, by the definition of the adjoint, i.e., $\langle \mathcal{A}(H), Z \rangle=\langle H, \mathcal{A}^* (Z)\rangle$,
we have
\begin{align}
    (\mathcal{A}^* (Z))_0
    &=-\operatorname{tr}Y_1(Z),\\
    (\mathcal{A}^* (Z))_k
    &=P_k\left[W_k(Z) - Y_{k+1}(Z) \right],
    \qquad k=1,\ldots,n-1,
    \label{eq:mf-adjoint-action}
\end{align}
where $P_k$ denotes the projection onto the space according to the selected gauge family.
Thus, both $\mathcal{A}$ and $\mathcal{A}^*$ can be evaluated through local matrix products without explicitly constructing
the SDP coefficient matrix.

Finally, we determine the step sizes of PDHG.
Since $\|\widehat{\Lambda}^{(k,b)}\|\leq1$, we have
\begin{equation}
    \left\|
        \widehat{\Lambda}^{(k,b)}H_k
        \bigl(\widehat{\Lambda}^{(k,b)}\bigr)^\top
    \right\|_{\mathrm F}
    \leq \|H_k\|_{\mathrm F}.
\end{equation}
Using this inequality, we obtain
\begin{align}
    \|\mathcal{A}(H)\|^2
    &=
    \sum_{k=1}^{n}\sum_{b=0}^{1}
    \|(\mathcal{A}(H))_{k,b}\|_{\mathrm F}^2
    \nonumber\\
    &\leq
    4 \sum_{k=1}^{n-1}
    \left(
        \|H_k\|_{\mathrm F}^2
        +\|H_{k-1}\|_{\mathrm F}^2
    \right) + 4 \|H_{n-1}\|_{\mathrm F}^2
    \nonumber\\
    &\leq
    8\sum_{k=0}^{n-1}\|H_k\|_{\mathrm F}^2
    =8\| H \|^2.
\end{align}
Hence,
\begin{equation}
    \| \mathcal{A} \|^2\leq8,
    \label{eq:mf-operator-bound}
\end{equation}
where $\| \mathcal{A} \|$ is the operator norm induced by
the Frobenius inner products.
Accordingly, we choose $\tau=\sigma=0.95/(2\sqrt{2})$, satisfying the step size condition $\tau\sigma\| \mathcal{A} \|^2<1$.
We set the maximum number of iterations of PDHG to $10000$ in numerical experiments.

Every $1000$ iterations within a PDHG run, we restart if the log of the best normalization factor has decreased by at least $0.05$ relative to the initial value of the current run.
Upon restarting, we employ the MPO that achieves the best normalization factor as the new reference MPO, and reinitialize the primal and dual variables.
Since the optimal objective value of the rescaled SDP is given by $H_{0,\mathrm{res}}^\star=(\alpha^\star/\alpha_{\mathrm{ref}})^2$,
this procedure brings the optimal objective value closer to the initial value $H_0=1$.
This is intended to improve the numerical convergence of PDHG while keeping the step sizes fixed.

The local blocks $\Lambda^{(k, b)}$, primal matrix variables $H_k$, and dual variables $Z$ require $\mathcal \mathcal{O}(n\chi_\mathrm{max}^2)$ memory.
Each PDHG iteration consists of local matrix products and eigenvalue decompositions, requiring at most $\mathcal{O}(n\chi_\mathrm{max}^3)$ operations.

\subsection{Gauge recovery and optimality bounds}

As shown in the proof of
Theorem~\ref{thm:gauge_optimization_optimality},
invertible gauges can be recovered from positive-definite
feasible matrices as $G_k=H_k^{1/2}$.
However, updated solutions of PDHG are not necessarily
positive semidefinite or feasible.
We therefore regularize their eigenvalues before taking the matrix square root to ensure the invertibility of the recovered gauges.

Let $H_k = V_k \operatorname{diag}(\lambda_{k,i}) V_k^\top$
be the eigendecomposition of $H_k$, and let $\lambda_{k,\max}=\max_i\lambda_{k,i}$.
For $\lambda_{k,\max}>0$, we set
\begin{equation}
    G_k\propto
    V_k\operatorname{diag}
    \left(
        \sqrt{
            \max\left\{
                \frac{\lambda_{k,i}}{\lambda_{k,\max}},
                \delta
            \right\}
        }
    \right)V_k^\top,
    \label{eq:mf-gauge-recovery}
\end{equation}
where $\delta>0$ is a relative eigenvalue floor and is set to $10^{-9}$ in numerical experiments.
The proportionality constant is determined such that $\det G_k=1$, fixing the redundant scalar freedom in the gauge transformation.
If $\lambda_{k,\max} \leq 0$, we instead set $G_k = I_{\chi_k}$.
Since the recovered gauges are invertible regardless of the feasibility of the primal updates, the resulting subnormalization factor, denoted by $\alpha_{\mathrm U}$, provides an upper bound on $\alpha^\star$.

To assess the optimality of the recovered gauges,
we evaluate a lower bound on $\alpha^\star$ using
dual feasible solutions.
For this purpose, we consider the dual of the SDP.
Using the definitions of $Y_k(Z)$ and $W_k(Z)$ in Eq.~\eqref{eq:mf-dual-chain}, the Lagrangian can be expressed as
\begin{align}
    \mathcal{L}(H,Z)
    &=
    H_0(1-Y_1(Z))
    \nonumber\\
    &\quad 
    + \sum_{k=1}^{n-1}
    \operatorname{tr}
    \left[
        H_k \bigl(W_k(Z) - Y_{k+1}(Z) \bigr)
    \right]
    + W_n(Z).
\end{align}
For symmetric primal matrix variables, the infimum of the Lagrangian over $H_0\geq0$ and $H_k\succeq0$ is finite if and
only if
\begin{equation}
    Y_k(Z)\preceq W_{k-1}(Z),
    \qquad k=1,\ldots,n,
\end{equation}
where $W_0=1$.
Under these conditions, the infimum equals $W_n(Z)$.
Thus, the dual SDP is given by
\begin{equation}
\begin{aligned}
    \underset{Z}{\operatorname{maximize}}
    \quad & W_n(Z)\\
    \text{subject to}\quad
    &Z_{k,b}\succeq0,\\
    &Y_k(Z) \preceq W_{k-1}(Z),
    \quad k=1,\ldots,n.
\end{aligned}
\end{equation}
By weak duality, any dual feasible solution provides
a lower bound
\begin{equation}
    W_n(Z) \leq H_{0}^\star.
\end{equation}
Since the dual update of PDHG do not necessarily satisfy the dual feasibility conditions, we modify them through congruence transformations in the forward order $k=1,\ldots,n$:
\begin{align}
    \Upsilon_k &= W_{k-1}^{1/2}(Y_k + \zeta_k I)^{-1/2},\\
    Z_{k,b}&\leftarrow \Upsilon_k Z_{k,b} \Upsilon_k^\top,
    \label{eq:mf-dual-repair}
\end{align}
where $\zeta_k>0$ ensures the invertibility of $Y_k + \zeta_k I$.
Then, it holds that
\begin{equation}
    \Upsilon_k Y_k \Upsilon_k^\top\preceq W_{k-1}.
\end{equation}
After each transformation, $W_k$ is recomputed from the modified dual variables and used in the transformation at the next site.
Thus, dual feasibility is ensured successively $k=1$ to $n$.
The resulting lower bound is given by $\alpha_{\mathrm L}=\alpha_{\mathrm{ref}}\sqrt{W_n(Z)}$.
The relative optimality gap is evaluated as
\begin{equation}
    g=\frac{\alpha_{\mathrm U}}{\alpha_{\mathrm L}}-1.
    \label{eq:mf-normalization-gap}
\end{equation}
We set $g \leq 10^{-3}$ for convergence criterion in numerical experiments.

\bibliographystyle{unsrt}
\bibliography{ref}

\end{document}